\RequirePackage{fix-cm}
\documentclass[smallextended]{svjour3}       
\smartqed  
\usepackage{cite}
\usepackage{caption}
\usepackage{subcaption}
\usepackage{graphicx, amsmath}
\usepackage{amsmath,amssymb,mathrsfs,textgreek}
\usepackage{float}
\usepackage{subfloat}
\usepackage{booktabs}
\usepackage{multirow}
\usepackage{rotating}
\graphicspath{ {./images/} }
\begin{document}

\title{Quasinormal modes and gravitational lensing of the Letelier BH with cosmological constant surrounded by a quintessence-like field}

\titlerunning{ }        

\author{Moichingmayum Tarique Aziz, Yenshembam Priyobarta Singh, Jyoti Dhruba Gogoi  \and
        Telem Ibungochouba Singh* 
}

\authorrunning{M. Tarique Aziz, Y. Priyobarta Singh, J. Dhruba Gogoi, T. Ibungochouba Singh } 

\institute{M. Tarique Aziz  \at
              Department of Mathematics, Manipur University, Canchipur, 795003, India \\
              \email{ztariq.a@gmail.com}           
           \and
           Y. Priyobarta Singh \at
           Department of Mathematics, Manipur University, Canchipur, 795003, India \\
           \email{priyoyensh@gmail.com}
           \and
             J. Dhruba Gogoi \at
           Department of Physics,  Madhabdev University, Lakhimpur, 784164, Assam, India\\
           \email{}
           \and
            T. Ibungochouba Singh* \at
              Department of Mathematics, Manipur University, Canchipur, 795003, India \\
               \email{ibungochouba@rediffmail.com}
}

\date{Received: date / Accepted: date}

\maketitle

\begin{abstract}
 We study the dynamics of massless perturbations ($s = 0, 1/2, 1$) of a Letelier BH with a cosmological constant and a quintessence-like field by employing the unified Teukolsky master equation in the Newman–Penrose formalism. By applying the 13th-order Pad$\acute{e}$-improved WKB method and the AIM method, the QNM frequencies for each state parameter $\omega_q$ of scalar, electromagnetic and Dirac perturbations are studied and we also analyse their relative error. Also, we investigate the effect of the cosmological constant $\Lambda$ and the quintessence normalization parameter $\mathcal{N}$ on the gravitational deflection angle of a relativistic massive particle in the Letelier BH with cosmological constant and a quintessence-like field by varying the quintessential state parameter $\omega_q$ using the RIM method in the weak-field limit. We also analyse the deflection angle of massive particles due to the deviation of the initial velocity $v_0$ from the speed of light, focusing on the $\mathcal{N}$-induced contribution.

\end{abstract}

\section{Introduction}
In general relativity, there are three stages in the evolution of the wave field around a black hole. The first stage is an initial burst that propagates directly from the source and depends on the initial form of the wave field. The second stage consists of damped oscillations, known as quasinormal modes (QNMs), which are independent of the initial perturbation and depend solely on the background BH spacetime; their quasinormal frequencies are complex due to radiation damping. The last stage is a late-time asymptotic tail  due to backscattering of wave off the long-range gravitational field. The equations governing black holes oscillations were obtained by  Regge and Wheeler \cite{ReggeWheeler1957}, and Zerilli \cite{Zerilli1971} for the uncharged  nonrotating  case; by Zerilli \cite{Zerilli1974} and Moncrief \cite{Moncrief19741975} for the charged nonrotating  case; and by Teukolsky \cite{Teukolsky1972} for the uncharged rotating  case.

After Chandrasekhar and Detweiler [6] and Vishveshwara [7] obtained black hole quasinormal modes (QNMs), determining black hole quasinormal frequencies has been of interest for several years. Many researchers have investigated QNMs in various spin-fields \cite{Chandrasekhar1983,CardosoLemos2001,Cho2003,PriyobartaChoudhuryIbungochoubaGogoi2015,ChoudhuryPriyobartaGogoiIbungochouba2026} across different black hole settings. Shu and Shen \cite{ShuShen2005} investigated the quasinormal modes of the Schwarzschild spacetime for spin fields ($s=0,1/2,1$) in a unified framework. Ref. \cite{PriyobartaIbungochouba2024} investigated the QNMs of spin-0 and spin-1/2 perturbations of the Schwarzschild-de Sitter black hole within bumblebee gravity. Cho \cite{Cho2003} studied QNM frequencies of the the spin-1/2 Schwarzschild spacetime. The QNMs for scalar perturbations of the Kerr-Newman-de Sitter-like spacetime were investigated \cite{MediaPriyobartaOnikaIbungochouba2025}.The stability of spacetime under small perturbations is governed by QNMs, and probing black hole parameters, such as mass, charge, and angular momentum, can uniquely identify the black hole by studying its quasinormal mode frequencies.Therefore, they serve as a fundamental tool for analysing the external behaviour of black holes. Chandrasekhar \cite{Chandrasekhar1983} defined them as solutions of the perturbation equations with complex characteristic frequencies that satisfy the boundary conditions appropriate for purely ingoing waves at the event horizon and purely outgoing waves at infinity (or at the cosmological horizon in asymptotically de Sitter spacetimes). External perturbations excite QNMs as damped oscillations whose complex frequencies depend on the background geometry, irrespective of the initial disturbance, and are observable in gravitational-wave signals \cite{Echeverria1989}. Moreover, many researchers have been analysing QNMs in modified theories of gravity to test deviations from Einstein’s General Relativity during the ringdown phase of gravitational wave detections \cite{ManfrediMureikaMoffat2018,PriyobartaRoshilaIbungochouba2025,RoshilaPriyobartaGogoiIbungochouba2026}. Since LIGO and VIRGO detected gravitational waves, there has been significant interest in studying QNMs. To calculate quasinormal frequencies, several methods have been proposed, including the Mashhoon method \cite{BlomeMashhood1984}, the continued fraction method \cite{Leaver1985}, the WKB approximation \cite{Iyer1987}, the P\"oschl-Teller method \cite{FerrariMashhood2003}, the Frobenius method \cite{KonoplyaZhidenko2011} and Asymptotic Iteration method (AIM) \cite{ChoCornell2009,ChoCornell2010}.

Letelier \cite{Letelier1979, Letelier1981} introduced a gauge-invariant model of a cloud of strings (Cos) and obtained the general solution to Einstein’s equation for a cloud of strings with spherical, plane, and cylindrical symmetry by considering the pressure or tension produced by the strings that form the cloud and treating the cloud of strings as the source of the gravitational field. Ref. \cite{BarbosaBezerra2016} derived the solution for a rotating black hole surrounded by a cloud of strings from its nonrotating counterpart by applying Newman and Janis' method \cite{NewmanJanis1965}.

The most important feature of the present universe is its accelerated expansion, supported by observations of Type Ia supernovae \cite{RiessKnop199820042003a,RiessKnop199820042003b,RiessKnop199820042003c}, cosmic microwave background (CMB) anisotropies \cite{BernardisMillerHalversonMasonSpergelPage200019992002200320032003a,BernardisMillerHalversonMasonSpergelPage200019992002200320032003b,BernardisMillerHalversonMasonSpergelPage200019992002200320032003c,BernardisMillerHalversonMasonSpergelPage200019992002200320032003d,BernardisMillerHalversonMasonSpergelPage200019992002200320032003e,BernardisMillerHalversonMasonSpergelPage200019992002200320032003f}, and the distribution of large-scale structure from surveys \cite{ScrantonTegmark20032004a,ScrantonTegmark20032004b}. These observations constrain the current state parameter $\omega_q$ to be close to the cosmological-constant value \cite{WeinbergOlivePospelovAlcaniz198920022004}, corresponding to the state with $\omega_q=-1$, and also indicate a slight time evolution of $\omega_q$. Many studies have considered the case in which the dark energy state equation varies with time. In particle physics, scalar fields are natural candidates for dark energy. Several scalar-field dark energy models have been proposed, including quintessence \cite{WetterichRatraCaldwellChiba1988198819982000}, K-essence \cite{ChibaScherrer20002004}, Tachyon field \cite{MazumdarFairbairnFeinstein200120022002} and Phantom (ghost) \cite{SchulzCaldwell20012002}. The quintessence model is a minimally coupled scalar field with a potential that decreases as the field value increases.  Consequently, the cosmological constant can be viewed as a special case of quintessence.  Solving Einstein’s field equations for a black hole surrounded by static, spherically symmetric quintessence with an additive, linear energy–momentum tensor, Kiselev \cite{Kiselev2003} obtained a static solution parameterised by the equation-of-state parameter $\omega_q$.

Gravitational lensing (GL) is the phenomenon in which the path of light is bent by the gravitational field of a massive object. This effect is predicted by Einstein’s theory of general relativity, proposed in 1915. Since then, astronomers worldwide have extensively studied and observed this effect \cite{Turner1990, BartelmannSchneider2001, Sauer2010}. GL acts as a natural telescope, producing distorted, magnified images of background sources and enabling the observation of celestial objects that would otherwise be too distant or too faint to detect directly. Consequently, researchers can estimate the large-scale distribution of matter throughout the universe by studying these light deflections and distortions, as well as the properties of the lensing mass. So, it is an important tool for studying astrophysics and cosmology, offering impactful insights into the nature and objects of our universe. There are two main types of GL, namely strong and weak lensing, distinguished by the degree of light bending. Strong gravitational lensing is of great significance for predicting features of gravity in the strong-field regime, comparing different gravitational theories, estimating black hole parameters, and analysing the nature of matter distributions in black hole backgrounds. As a result, a substantial body of literature has developed on this topic \cite{Will2018,PriyobartaMediaIbungochouba2025,RoshilaMediaPriyobartaIbungochouba2026}. Schneider {\it et al.} \cite{ScheinderEhlessPsaltis2018} proposed the first theoretical foundation of weak gravitational lensing, providing a framework for analysing observational effects. The Gauss-Bonnet theorem for computing the bending angle of light \cite{GibbonsWerner2008} was originally formulated for asymptotically flat spacetimes, in which the source and the observer are taken to be at infinity. For spacetimes that are not asymptotically flat, such as those with a positive cosmological constant, it must be extended to a source and an observer at finite distance \cite{Ishihara2016}. The method formulated by Rindler and Ishak \cite{RindlerIshak2007} addresses this case directly by measuring the bending angle locally via the invariant angle formula. Many researchers have employed this method in various spacetime settings \cite{SultanaKazans2010, GurtugMangut2019, IshakRindler2008}, confirming the cosmological constant's contribution to the weak deflection angle in Schwarzschild-de Sitter spacetime. Recent studies have supported this result \cite{HeZhou202, Sultana2013}.

In this work, we derive the effective potentials for the massless arbitrary spins $(s=0,1/2,1)$ using the Newman-Penrose formalism and discuss their graphs. We obtain QNMs using WKB and AIM methods and perform a relative error analysis of these two methods in the Letelier spacetime with a cosmological constant and a quintessence-like field. We extend the RIM method to evaluate the gravitational bending of a relativistic massive particle up to the second post-Minkowskian (2 PM) order in the Letelier spacetime with a cosmological constant and a quintessence-like field, and discuss the $\Lambda$-induced and $\mathcal{N}$-induced contributions to the deflection angle of massive particles. We also study velocity corrections to the deflection angle arising from $\Lambda$- and $\mathcal{N}$-induced effects within the weak-field, small-angle approximation, assuming that the source and observer of the massive particle are static relative to the gravitational lens..

This paper is organised as follows. In Sec. 2, we derive the effective potentials for scalar, electromagnetic, and Dirac fields perturbations for the Letelier BH with cosmological constant surrounded by quintessence like fields. The QNMs for all perturbations are calculated by using WKB and AIM methods in Sec.3. In Sec. 4, we calculated the gravitational weak deflection angle of the massive particle of the black hole using RIM method. The velocity correction is also discussed in Sec. 5. The conclusion is given in Sec. 6.

\section{ Black Hole Perturbations}

The Letelier BH with a cosmological constant, surrounded by a quintessence-like field, was discussed in \cite{Dias2019}.
The line element is given by 

\begin{equation}\label{eqn1}
	ds^2=
	f(r)dt^2-f(r)^{-1}dr^2-r^2(d\theta^2+\sin^2\theta d\phi^2)
	,
\end{equation}
where the metric function is defined as
\begin{equation}\label{eqn2}
	f(r)=1-\hat{\alpha}-\frac{2M}{r}-\frac{\mathcal{N}}{r^{3\omega_q+1}}-\frac{\Lambda}{3}r^2.
\end{equation}
Here, $\mathcal{N}$ is the quintessence field parameter, $\omega_q$ is the quintessential state parameter, $M$ is the mass of the black hole, $\Lambda$ denotes the cosmological constant, and $\hat{\alpha}$ is the Cos parameter.

The non-zero Newman-Penrose spin coefficients of the metric are 
\begin{equation}\label{eqn3}
	\rho=-\frac{1}{r},\quad \mu=-\frac{f(r)}{2r},\quad \gamma=\frac{1}{4}\frac{df(r)}{dr},
	\quad \alpha=-\beta=-\frac{\cot\theta}{2\sqrt{2}r},
\end{equation}
It is known that the Eq.
\eqref{eqn1} is a Petrov type D in the classification and the Weyl Conformal tensor $\Psi_2$ is given by 

\begin{equation}\label{eqn4}
	\Psi_2=-\frac{M}{r^3}-\frac{\hat{\alpha}}{6 r^2}-\frac{(3\omega_q+2)(3\omega_q+3)\mathcal{N}}{12}\frac{1}{r^{3\omega_q+3}}.
\end{equation}

In the Newman-Penrose formalism, Refs. \cite{ShuShen2005,TeukolskyPress19731974,Press1973,NewmanGoldberg19661967} discussed the Teukolsky's master equation for massless arbitrary spin ($s=0,1/2,1$) which are given by

\begin{equation}\label{eqn5} 
	\begin{split}
		\Bigl\{&[D-(2s-1)\epsilon+\epsilon^{*}-2s\rho-\rho^{*}](\bar{\Delta}-2s\gamma+\mu)-(s-1)(2s-1)\Psi_{2}\\&-[\delta-(2s-1)\beta-\alpha^{*}-2s\tau+\pi^{*}](\bar{\delta}-2s\alpha+\pi)\Bigr\}\Phi_{s}=0,
	\end{split}
\end{equation}
and
\begin{equation}\label{eqn6}
	\begin{split}
		\Bigl\{&\Big[\tilde{\Delta}+(2s-1)\gamma-\gamma^*+2s\mu+\mu^*\Big](D+2s\epsilon-\rho)-(s-1)(2s-1)\Psi_2\\& -\Big[\tilde{\delta}+(2s-1)\alpha+\beta^*+2s\pi-\tau^*\Big](\delta+2s\beta-\tau)\Psi_2\Bigr\}\Phi_{-s}=0.
	\end{split}
\end{equation}

We shall discuss the behaviour of bosonic and fermionic perturbations in the Letelier BH with cosmological constant $\Lambda$ surrounded by a  quintessence-like field.

We assume the wave-functions in Eqs. \eqref{eqn5} and \eqref{eqn6} as a superposition of different modes with time- and $\phi$-dependence given by $e^{-i(\omega t+m\phi)}$, i.e., \cite{ShuShen2005}

\begin{eqnarray}\label{eqn7}
	&&\Phi_s=R_{+s}(r)A_{+s}(\theta) e^{i(\omega t+m\phi)},\cr&&
	\Phi_{-s}=R_{-s}(r)A_{-s}(\theta) e^{-{i(\omega t+m\phi)}},
\end{eqnarray}

Let us consider the following transformations 
\begin{eqnarray}\label{eqn8}
	P_{+s}=\Delta^s R_{+s}, \qquad P_{-s}=r^{2s} R_{-s}.
\end{eqnarray}
where $R_{\pm s}$ and $A_{\pm s}$ are functions of $r$ and $\theta$ respectively, and $\Delta=r^2f$.
Substituting Eqs. \eqref{eqn3}, \eqref{eqn4}, \eqref{eqn7}, and \eqref{eqn8} in the Eqs. \eqref{eqn5} and \eqref{eqn6}, the pairs of decoupled equations can be found as \cite{ShuShen2005}

\begin{equation}\label{eqn9}
	[\Delta \mathcal{D}_{1-s}\mathcal{D}_{0}^{\dagger}-2(2s-1)i\omega r]P_{+s}=\lambda P_{+s}, 
\end{equation}
\begin{equation}\label{eqn10}
	\mathscr{L}_{1-s}^{\dagger} \mathscr{L}_s A_{+s}=-\lambda A_{+s}.
\end{equation}
and
\begin{equation}\label{eqn11}
	[\Delta \mathcal{D}_{1-s}^{\dagger}\mathcal{D}_{0}+2(2s-1)i\omega r]P_{-s}=\lambda P_{-s},
\end{equation}
\begin{equation}\label{eqn12}
	\mathscr{L}_{1-s} \mathscr{L}_s^{\dagger} A_{-s}=-\lambda A_{-s}.
\end{equation}
where $\lambda$ denotes the separation constant.

The separation constant $\lambda$ derived from Eqs. \eqref{eqn5} and \eqref{eqn6} is not distinguishable because it is a parameter which is to be derived by the fact that $A_{+s}$ must be analytic at the boundary conditions $\theta=0$ and $\theta=\pi$. Replacing $\theta$ by $\pi-\theta$, the operator acting on $A_{-s}$ on the left hand side of the Eq. \eqref{eqn12} is equated to the one on $A_{+s}$ in Eq. \eqref{eqn10}.

The separation constant for bosons of Schwarzschild black hole can be taken as \cite{ShuShen2005,Press1973,NewmanGoldberg19661967} \\
$\lambda=(l+|s|)(l-|s|+1),$

$l=|s|, |s|+1, \ldots$.

Similarly, for fermions, it can be written as \\
$\lambda=(j+|s|)(j-|s|+1)$,
$j=|s|, |s|+1,\ldots$ and $j=l\pm|s|$.

where $l$ and $j$ are the angular momentum number and total quantum number respectively.

We can write the operators $\mathcal{D}_0$ and $\mathcal{D}_{0}^{\dagger}$ by introducing tortoise coordinate transformation $dr_{*}=\frac{1}{f}dr$ as follows
\begin{eqnarray}\label{eqn13}
	\mathcal{D}_0=\frac{1}{f}\Upsilon_{+} &\text{and}& \mathcal{D}_{0}^{\dagger}=\frac{1}{f}\Upsilon_{-},
\end{eqnarray}
where $\Upsilon_{\pm}=\frac{d}{dr_*}\pm i\omega$.
By applying the transformation $Y=r^{1-2s} P_{+s}$, Eq. \eqref{eqn9} becomes

\begin{eqnarray}\label{eqn14}
	\frac{r^{2s+1}}{f}\Bigl\{\Upsilon^2 Y+\Bigl[\frac{d}{dr_*}\Bigl(\ln\frac{r^{2s}}{f^s}\Bigr)\Bigr](\Upsilon_{-}Y)\Bigr\}+\Bigl[r^{2s}f^{s}\Bigl(\frac{d}{dr}f^{1-s}\Bigr)-\lambda r^{2s-1}\Bigr]Y=0,
\end{eqnarray}

where $\Upsilon^2=\frac{d^2}{dr_*^2}+\omega^2$. After some calculations,
one can write Eq. \eqref{eqn14} in the form 

\begin{eqnarray}\label{eqn15}
	\Upsilon^2 Y+P\Upsilon_- Y-QY=0,
\end{eqnarray}
where
\begin{eqnarray}\label{eqn16}
	P=\frac{d}{dr_*}\Bigl(\ln\frac{r^{2s}}{f^s}\Bigr),\quad Q=\frac{f}{r^2}\Bigl[\lambda-(1-s)(2s-1)rf'\Bigr].
\end{eqnarray}

Now, we want to transform Eq. \eqref{eqn15} to a one-dimensional wave-equation of the form
\begin{eqnarray}\label{eqn17}
	\Upsilon^2 Z=VZ,
\end{eqnarray}
where $V$ represents potential.

We apply the transformation theory proposed in Ref. \cite{Chandrasekhar1983} to find this problem, therefore $Y$ is related to $Z$ as follows
\begin{eqnarray}\label{eqn18}
	Y=\xi\Upsilon_+\Upsilon_+Z+W\Upsilon_+Z,
\end{eqnarray}	
where $\xi$ and $W$ are the unknown functions of $r_*$ to be calculated. Applying the method used in Ref. \cite{Chandrasekhar1983}, the following four equations are derived as 
\begin{equation}\label{eqn19}
	\chi=\xi V+\frac{dT}{dr_*},
\end{equation}
\begin{equation}\label{eqn20}
	\chi V-Q\xi V=\frac{f^s}{r^{2s}}\frac{d\hat{\beta}}{dr_*},
\end{equation}
\begin{equation}\label{eqn21}
	\frac{d}{dr_*}\Bigl(\frac{r^{2s}}{f^s}\chi\Bigr)=\frac{r^{2s}}{f^s}(QT-2i\omega\xi)+\hat{\beta},
\end{equation}
\begin{equation}\label{eqn22}
	\chi \Bigl(\chi-\frac{dT}{dr_*}\Bigr)+\frac{f^s}{r^{2s}}\hat{\beta} T=\frac{f^s}{r^{2s}}K,
\end{equation}
where $K$ is a constant, and $\chi$, $T$, and $\hat{\beta}$ are the arbitrary functions of $r_*$.

Our aim is to seek the solutions of Eqs. \eqref{eqn19}-\eqref{eqn22}. These four equations contain five arbitrary functions $\chi$, $\hat{\beta}$, $\xi$, $T$, and $V$. Hence finding of useful solutions from the four equations is very difficult.

It is well known that $\chi$ and $V$ do not depend on $\omega$. Applying the result obtained in Ref. \cite{Chandrasekhar1983}, $T$, $\hat{\beta}$, and $K$ can be expressed as 

\begin{equation}\label{eqn23}
	T=T_1(r_*)+2i\omega h(s),\quad K=\varkappa_1+2i\omega \varkappa_2,
	\quad\hat{\beta}=\beta_1(r_*)+2i\omega \beta_2,
\end{equation}

where $h(s)$ is the function of $s$ and $\beta_2$, $\varkappa_1$, $\varkappa_2$ are constants.
In this paper, we adopt the choice discussed in \cite{ShuShen2005} as

\begin{equation}\label{eqn24}
	h(s)=\frac{1}{6}s(2s-1)(6s^2-23s+23),\quad \text{for} \quad
	s=0, \frac{1}{2}, 1.
\end{equation}

Substituting Eq. \eqref{eqn23} into Eqs. \eqref{eqn21} and \eqref{eqn22}, and then separating them by equating the real parts and imaginary parts, we have the following equations

\begin{eqnarray}\label{eqn25}
	\frac{d}{dr_{*}}\Bigl(\frac{r^{2s}}{f^{s}}\chi\Bigr)=\frac{r^{2s}}{f^{s}}QT_{1}+\beta_1,
\end{eqnarray}
\begin{eqnarray}\label{eqn26}
	\chi=h(s)Q+\frac{f^{s}}{r^{2s}}\beta_2,
\end{eqnarray}
and
\begin{eqnarray}\label{eqn27}
	\varkappa_2=\beta_1 h(s)+\beta_2 T_1,
\end{eqnarray}
\begin{eqnarray}\label{eqn28}
	\chi^{2}-\chi\frac{dT_{1}}{dr_{*}}+\frac{f^{s}}{r^{2s}}\beta_1T_1=\frac{f^s}{r^{2s}}\varkappa,
\end{eqnarray}
where $\varkappa=\varkappa_1+4\omega^2 h(s)\beta_2$.
We define $F=\frac{r^{2s}}{f^s}Q$ and $F,_{r_{*}}$ is the derivative of $F$ with respect to $r_{*}$. Substituting Eqs. \eqref{eqn26} and \eqref{eqn27} into Eq. \eqref{eqn28}, we get
\begin{eqnarray}\label{eqn29}
	T_{1}=\frac{h^{2}F,_{r_{*}}-\varkappa_2}{hF-\beta_2},
\end{eqnarray}
Using Eq. \eqref{eqn29} in Eq. \eqref{eqn27}, we derive the value of $\beta_{1}$ as
\begin{eqnarray}\label{eqn30}
	\beta_{1}=\frac{\varkappa_2 F-\beta_2 h F,_{r_{*}}}{hF-\beta_2},
\end{eqnarray}
Combining Eqs. \eqref{eqn26}-\eqref{eqn30}, we obtain
\begin{eqnarray}\label{eqn31}
	\frac{f^s}{r^{2s}}(hF+\beta_2)^2-h^2\frac{(hF+\beta_2)}{(hF-\beta_2)}F,_{r_*,r_*}+\frac{(h^4F,_{r_*}^{2}-\varkappa_2^{2})}{(hF-\beta_2)^2}=\varkappa,
\end{eqnarray}
It is noted that the chosen form of the solutions exists if they hold Eq. \eqref{eqn31}. Seeking the values of $\beta_2$, $\varkappa$, and $\varkappa_2$ which satisfy Eq. \eqref{eqn31} is an important step to derive the potential function $V$. Since the term $\varkappa_2^2$ appears in Eq. \eqref{eqn31}, the two branches of solutions corresponding to $+\varkappa_2$ and $-\varkappa_2$ satisfying Eq. \eqref{eqn31} will exist.
Hence, the effective potential can be expressed \cite{ShuShen2005} as
\begin{eqnarray}\label{eqn32}	
	V^{\pm}=\frac{f^s}{r^{2s}}F-\frac{(hF-\beta_2)hF,_{r_*,r_*}-h^{2}F,_{r_*}^{2} }{(hF-\beta_2)^2}\mp\frac{\varkappa_2 F,_{r_*}}{(hF-\beta_2)^2},
\end{eqnarray}

We observe that for $s=0, 1$ in Eq. \eqref{eqn32}, $V^{+}$ is equal to $V^{-}$. We derive the reduced form of $V^{\pm}$ by introducing a new function $B$ for the case of $s=1/2$ \cite{Chandrasekhar1983,ShuShen2005} as
\begin{eqnarray}\label{eqn33}
	B=\frac{f^{|s-1|}}{r^{2|s-1|}[\lambda-(1-s)(2s-1)rf^{'}]}.
\end{eqnarray}
We obtained the simpler form of $V^{\pm}$ discussed in \cite{Chandrasekhar1983,ShuShen2005} as follows
\begin{eqnarray}\label{eqn34}
	V^{\pm}={\pm}\varkappa_2\frac{dB}{dr_{*}}+\varkappa_2^{2}B^{2}+\varkappa B.
\end{eqnarray} 
The effective potential $V^{+}$ and $V^{-}$ contained in Eq. \eqref{eqn34} are isospectral \cite{Chandrasekhar1983,AndersonPrice19881991} and they will possess the same frequencies of quasinormal modes. Hence we focus on $V^{+}$ only for calculating of quasinormal modes.

Thus, the radial Eq. \eqref{eqn9} is transformed to a one dimensional wave equation as 
\begin{eqnarray}\label{eqn35}
	\frac{d^2Z}{dr_{*}^2}+(\omega^2-V)Z=0.
\end{eqnarray}  
The effective potential of the three perturbations can be recast as 
\begin{eqnarray}\label{eqn36}
	V=\frac{f^s}{r^{2s}}F-\frac{(hF-\beta_2)hF,_{r_*,r_*}-h^{2}F,_{r_*}^{2}+\varkappa_2 F,_{r_*}}{(hF-\beta_2)^2},
\end{eqnarray} 
where we denote $V$ as $V^{+}$ and $F$ is the known function of $r_*$.

\subsection{Potentials for each field}
For scalar field ($s=0$), the effective potential with the choice of $\beta_2=2\lambda$, $\varkappa_2=0$ and $h=0$ from Eq. \eqref{eqn36} can be derived as
\begin{eqnarray}\label{eqn37}
	V_0=\frac{f}{r^2}(\lambda+rf'),
\end{eqnarray}  
where $\lambda=\ell(\ell+1)$.
Similarly, the effective potential of the electromagnetic field ($s=1$) by choosing $\beta_2=-\lambda$, $\varkappa_2=0$ and $h=1$ is
\begin{eqnarray}\label{eqn38}
	V_1^{\pm}=\lambda\frac{f}{r^2},
\end{eqnarray}  
where $\lambda=\ell(\ell+1)$.

And for Dirac field ($s=1/2$), with $\beta_2=-\lambda$, $\varkappa_2=\lambda^{\frac{3}{2}}$ and $h=0$, the effective potential is obtained as
\begin{eqnarray}\label{eqn39}
	V_{1/2}^{\pm}=\pm\sqrt{\lambda}\frac{d}{dr_*}\left(\frac{\sqrt{f}}{r}\right)+\lambda\frac{f}{r^2},
\end{eqnarray}
where $\lambda=(\ell+\frac{1}{2})^2$.

\begin{figure}[h!]
	\centering
	\subfloat[$\omega_q=-2/3$]
	{\includegraphics[width=170pt,height=170pt]{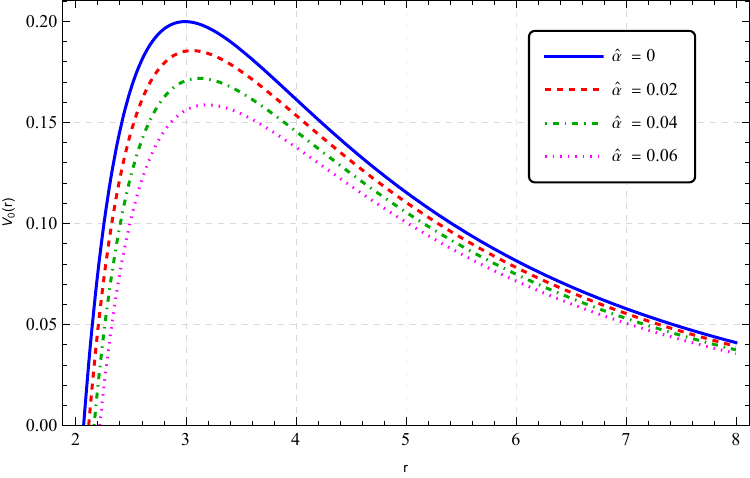}}
	\hfill
	\subfloat[$\omega_q=-1/3$]
	{\includegraphics[width=170pt,height=170pt]{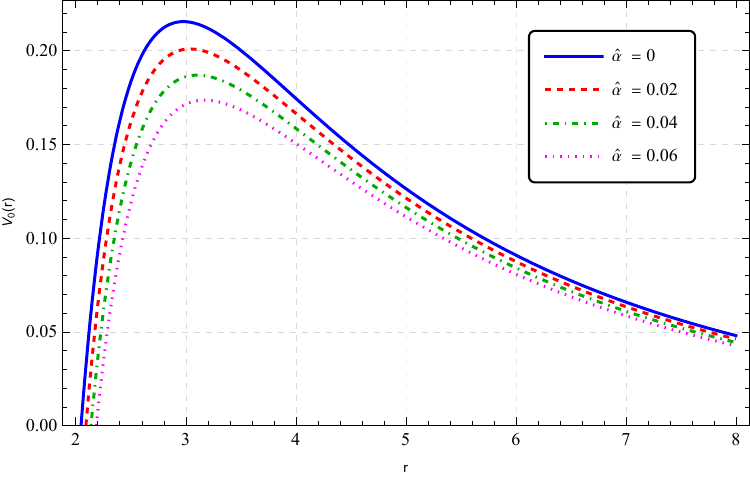}}
	\hfill
	\subfloat[$\omega_q=-1$]
	{\includegraphics[width=170pt,height=170pt]{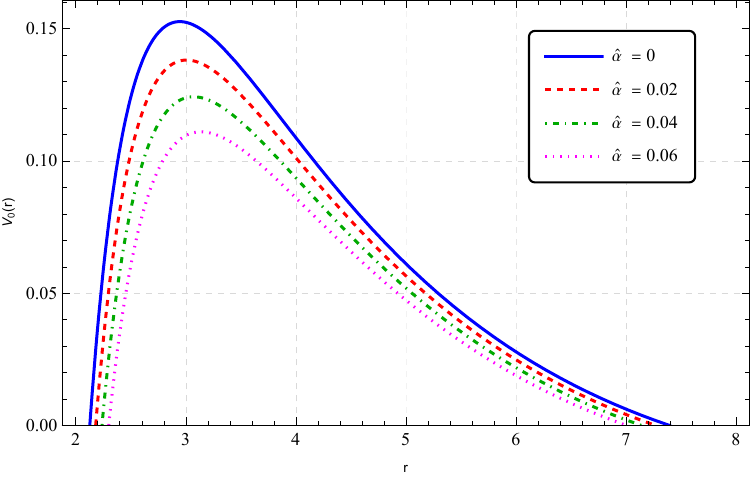}}
	\hfill
	\subfloat[$\hat{\alpha}=0.02$]
	{\includegraphics[width=170pt,height=170pt]{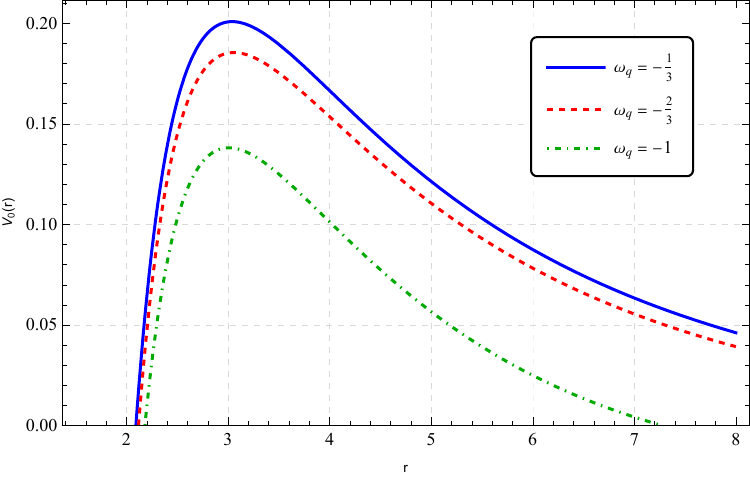}}
	\caption{The graph of  $V_0$ vs  $r$ for various values of $\hat{\alpha}$  and $\omega_q$  with fixed $\ell=2$, $M=1$, $\Lambda=0.01$ and $\mathcal{N}=0.01$.}
	\label{fig1}
\end{figure}

\begin{figure}[h!]
	\centering
	\subfloat[$\omega_q=-2/3$]{\includegraphics[width=170pt,height=170pt]{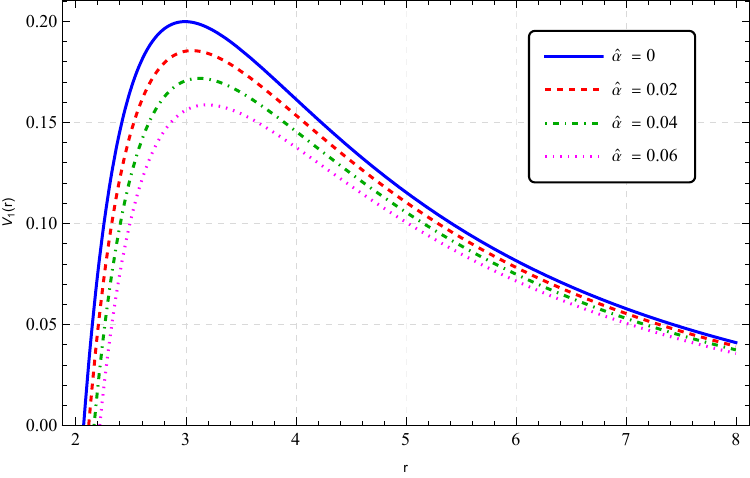}}
	\hfill
	\subfloat[$\omega_q=-1/3$]{\includegraphics[width=170pt,height=170pt]{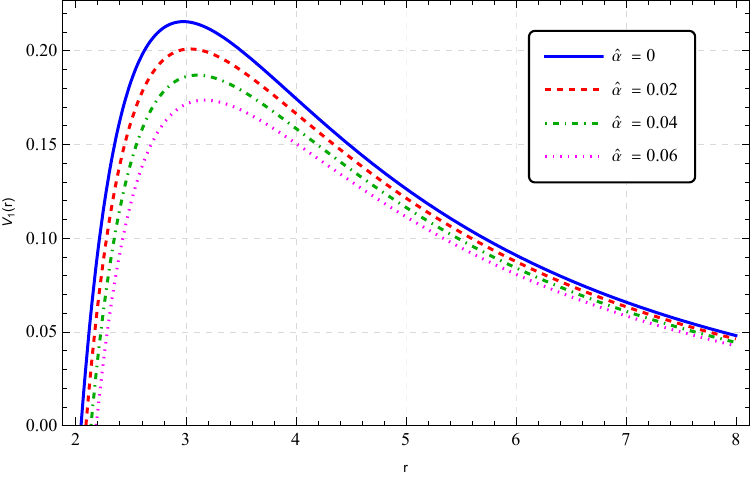}}
	\hfill
	\subfloat[$\omega_q=-1$]{\includegraphics[width=170pt,height=170pt]{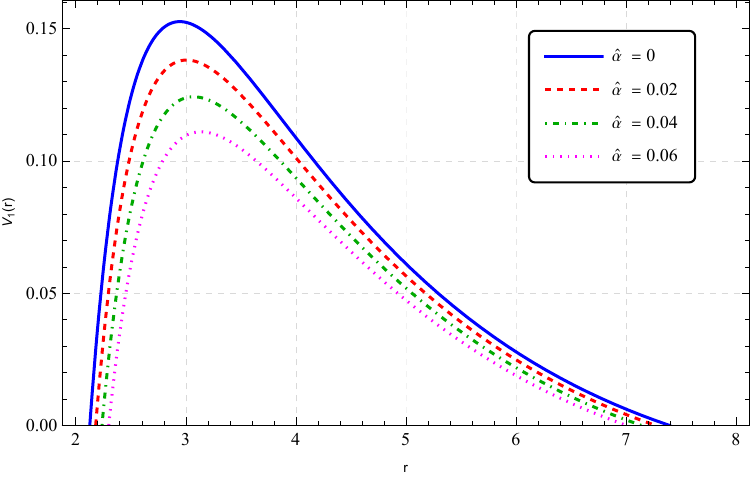}}
	\hfill
	\subfloat[$\hat{\alpha}=0.02$]{\includegraphics[width=170pt,height=170pt]{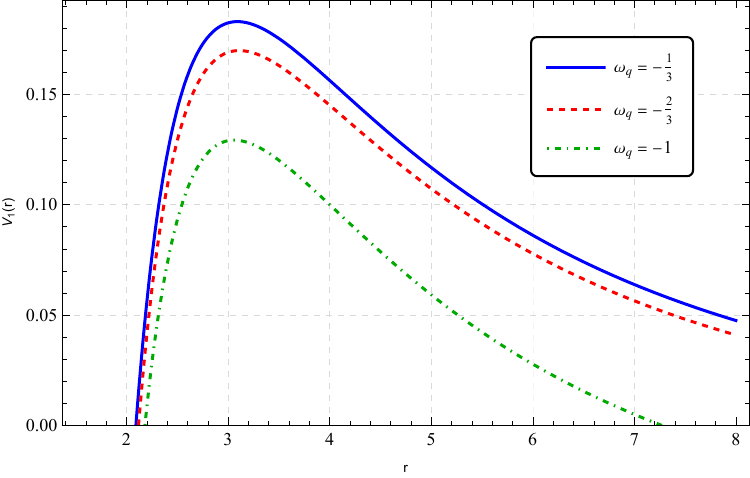}}
	\caption{The graph of $V_1$ vs $r$ for various values of $\hat{\alpha}$ and $\omega_q$  with fixed $\ell=2$, $M=1$, $\Lambda=0.01$ and $\mathcal{N}=0.01$.}
	\label{fig2}
\end{figure}

\begin{figure}[h!]
	\centering
	\subfloat[$\omega_q=-2/3$]{\includegraphics[width=170pt,height=170pt]{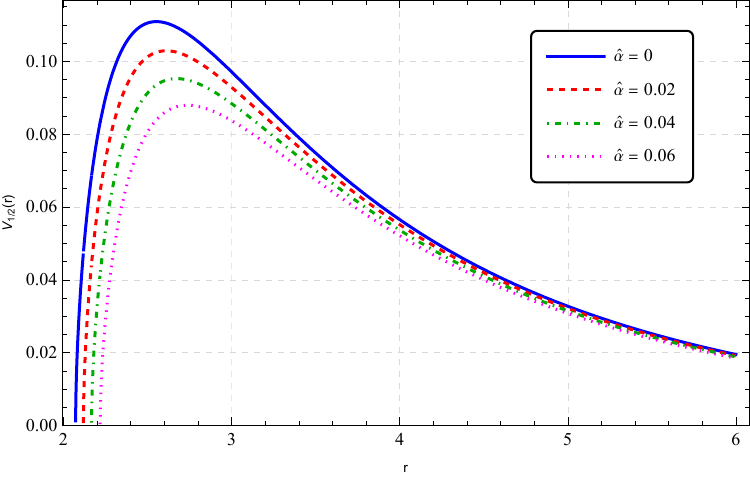}}
	\hfill
	\subfloat[$\omega_q=-1/3$]{\includegraphics[width=170pt,height=170pt]{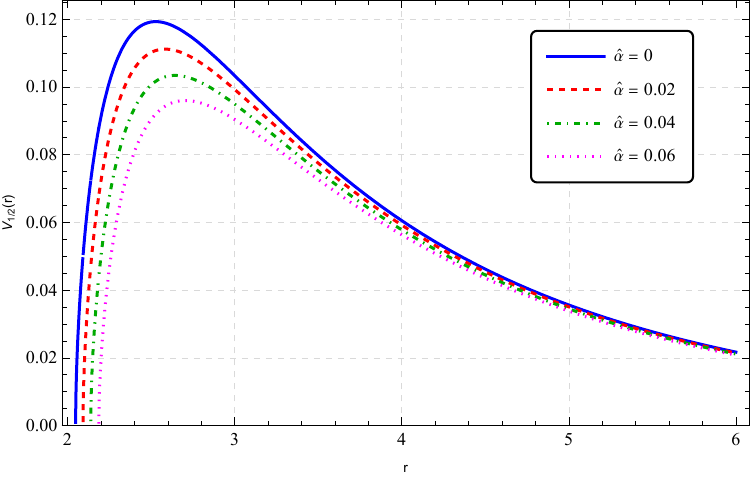}}
	\hfill
	\subfloat[$\omega_q=-1$]{\includegraphics[width=170pt,height=170pt]{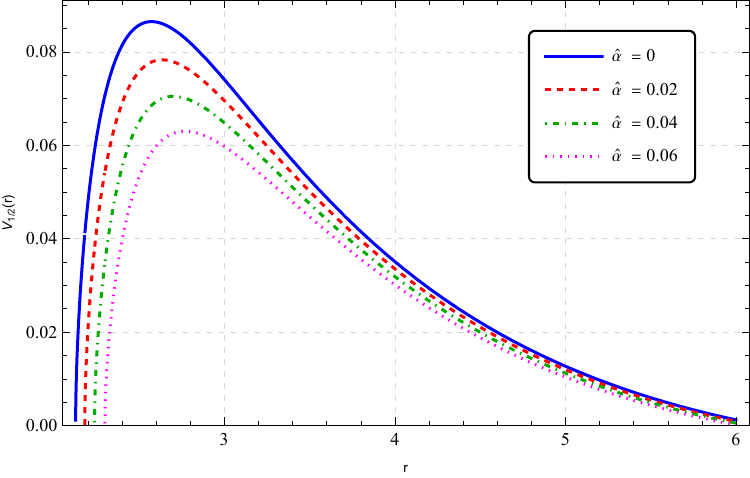}}
	\hfill
	\subfloat[$\hat{\alpha}=0.02$]{\includegraphics[width=170pt,height=170pt]{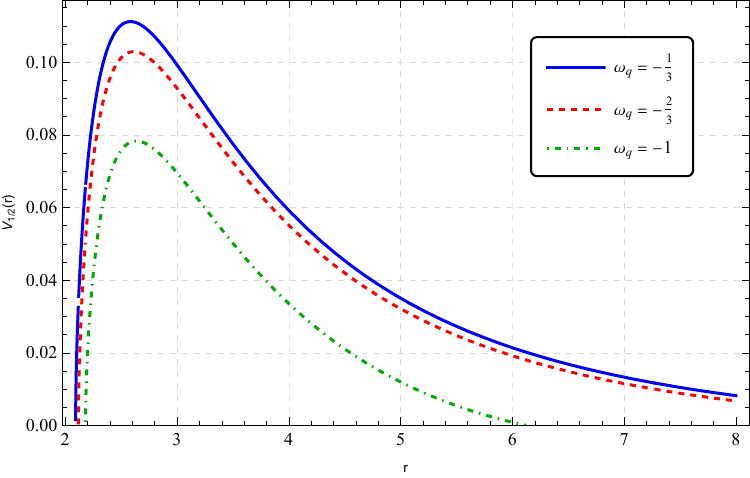}}
	\caption{The graph of $V_{1/2}$ vs $r$ for various values of $\hat{\alpha}$  and $\omega_q$  with fixed $\ell=2$, $M=1$, $\Lambda=0.01$ and $\mathcal{N}=0.01$.}
	\label{fig3}
\end{figure}

The effective potential relates to the black hole with cosmological constant in the presence of a cloud of strings and a quintessence-like field for each spin.
The effective potential of scalar perturbation of the black holev initially increases with $r$ for all values of $\hat{\alpha}$, attains a maximum around $r\approx3$, and then decreases gradually as $r$ increases. As $\hat{\alpha}$ increases from 0 to 0.06, the height of the potential barrier decreases progressively, indicating that $\hat{\alpha}$ weakens the effective potential barrier when $\omega_q=-2/3$, as shown in Fig. 1(a). The same behaviour is observed for $\omega_q=-1/3$ and $\omega_q=-1$, as shown in Figs. 1(b) and 1(c) respectively. For corresponding values of $\hat{\alpha}$, the peak values for $\omega_q=-1/3$ are slightly higher than those for $\omega_q=-2/3$, $-1$, indicating that the quintessence state parameter influences the strength of the effective potential barrier. Fig. 1(d) demonstrates the influence of the quintessence parameter $\omega_q$ on the effective potential. The height of the effective potential decreases as $\omega_q$ shifts from -1/3 to -1, indicating that the quintessence field perturbs the effective potential experienced by scalar perturbations, thereby shifting their corresponding wave-propagation characteristics. Similar observation for Dirac and electromagnetic field perturbations are shown in Figs. 2 and 3 respectively.

\section{Quasinormal modes}
In this section, we will calculate the QNM frequency $\omega$ defined as the eigenvalue of the master equation \eqref{eqn35}, using the WKB method and the AIM. The solutions of the master equation must satisfy appropriate boundary conditions: purely ingoing waves at the event horizon and purely outgoing waves at the cosmological horizon. We will also discuss the reliability of the results from these two methods using relative error analysis.

\subsection{Quasinormal modes via WKB method}
Schutz and Will \cite{SchutzWill1985} proposed the WKB method, and later Iyer and Will \cite{Iyer1987,IyerWill1987} extended it to third order to find the quasinormal modes of black holes. The QNMs of the Letelier black hole with cosmological constant surrounded by a cloud of strings and a quintessence-like field will be analysed by using the Pad$\acute{e}$-improved WKB-13th order approximation for multiple spins ($s=0,1,1/2$) perturbation. The 13th order WKB formula for determining the quasinormal frequencies is defined by 

\begin{eqnarray}\label{eqn40}
	i\frac{\omega^2-V_0}{\sqrt{-2V''_0}}-\sum_{j=2}^{13}\Omega_j=n+\frac{1}{2},
\end{eqnarray}
where $V_0$ denotes the maximum height of the potential and $V_0''$ is the  second derivative w. r. t. the tortoise coordinate calculated at the radius where the peak effective potential is located. The values of the correction terms $\Omega_j$ are given in \cite{Konoplya2019} that depend on the value of the potential and its higher derivatives at the maximum.

\subsection{Quasinormal modes via AIM}

In this section, we will use the AIM to calculate the QNM frequency. It is an asymptotic, approximate technique proposed by Ciftci {\it et al.} for solving homogeneous second-order ordinary differential equations that arise in theoretical and mathematical methods \cite{Ciftci2003,Ciftci2005,Bayrak2006,BayrakKocak2006,Champion2008}. This method is widely used in relativistic and non-relativistic quantum mechanics and black hole perturbation theory involving eigenvalues due to its accuracy and computational efficiency. By expanding the perturbation solution around a singular point and applying a recursion relation among successive derivatives, the AIM method yields precise QNM frequencies. This method was used to determine accurate QNM frequencies of field perturbations in RN-like BH and Schwarzschild BH spacetimes in asymptotically flat and dS spacetimes \cite{PriyobartaMediaIbungochouba2025,ChoCornell2010}. Additionally, QNM frequencies of various black holes in several modified gravity theories \cite{Ponglertsakul2019,Ponglertsakul2020,Wuthicharn2022,Liu2023} have been studied using the AIM method. We will compute the QNM frequencies of the Scalar, Electromagnetic, and Dirac field perturbations in the Letelier spacetime with a cosmological-constant surrounded by quintessence-like field BH by varying the parameters.

Consider a new variable $y=\frac{1}{r}$ and Eq. \eqref{eqn35} can be expressed as 
\begin{eqnarray}\label{eqn41}
	p_{-\frac{2}{3}}(y)^2\psi''(y)+p_{-\frac{2}{3}}(y)p_{-\frac{2}{3}}'(y)\psi'(y)+(\omega^2-V(y))\psi(y)=0,
\end{eqnarray}
where, 
\begin{eqnarray}\label{eqn42}
	p_{-\frac{2}{3}}(y)=(1-\hat{\alpha})y^2-2My^3-\mathcal{N}y-\frac{\Lambda}{3}.
\end{eqnarray}
The similar expressions of Eqs. \eqref{eqn41} and \eqref{eqn42} when $\omega_q=-1, -1/3$ are given in Appendix A.

The metric function \eqref{eqn2} can be expressed as
\begin{eqnarray}\label{eqn43}
	f(y)=-\frac{2M}{y^2}(y-y_1)(y-y_2)(y-y_3).
\end{eqnarray}

The surface gravity of the black hole can be written as  \cite{priyojhep, ibungo2010b}
\begin{eqnarray}\label{eqn44}
	&&\kappa_i=\frac{1}{2}\frac{df(r)}{dr}\Big|_{r\rightarrow r_i}\cr&&\quad
	=-\frac{1}{2}p'_{-\frac{2}{3}}(y_i)=M\prod_{y_j\neq y_i}(y_i-y_j).
\end{eqnarray}

Also, the tortoise coordinate can be written as 
\begin{eqnarray}\label{eqn45}
	&&r_*=-\int\frac{1}{y^2f(y)}dy\cr&&\quad=-\int\sum_{i=1}^{3}\frac{G_i}{y-y_i}dy,
\end{eqnarray}
where 
\begin{eqnarray}\label{eqn46}
	G_i=-\frac{1}{2\kappa_i}.
\end{eqnarray}

Hence, the above tortoise coordinate Eq. \eqref{eqn45} becomes
\begin{eqnarray}\label{eqn47}
	r_*=\ln\Bigg(\prod_{i=1}^{3}|y-y_i|^{\frac{1}{2\kappa_i}}\Bigg).
\end{eqnarray}

Let the wave function be 
\begin{eqnarray}\label{eqn48}
	\psi(y)=e^{i\omega r_*}\zeta(y),
\end{eqnarray}
and choose the function $\zeta(y)$, to scale out the divergent behavior at the event horizon, as
\begin{equation}\label{eqn49}
	\zeta(y)=(y-y_1)^{-\frac{i\omega}{\kappa_1}}\eta(y).
\end{equation}
where $y_1=\frac{1}{r_1}$ and $r_1$ is the event horizon of the black hole and $\kappa_1$ denotes the surface gravity at $r_1$. Using Eqs. \eqref{eqn48} and \eqref{eqn49}, the Eq. \eqref{eqn41} becomes 
\begin{eqnarray}\label{eqn50}
	\eta''(y)=\lambda_0\eta'(y)+S_0\eta(y),
\end{eqnarray}

where
\begin{eqnarray}\label{eqn51}
	\lambda_0=\frac{2i\omega}{(y-y_1)\kappa_1}+\frac{2i\omega-p_{-\frac{2}{3}}'(y)}{p_{-\frac{2}{3}}(y)},
\end{eqnarray}
\qquad and 
\begin{eqnarray}\label{eqn52}
	S_0=\frac{\omega^2}{(y-y_1)^2\kappa_1^2}-\frac{i\omega}{(y-y_1)^2\kappa_1}+\frac{2\omega^2}{(y-y_1)\kappa_1 p_{-\frac{2}{3}}(y)}+\frac{i\omega p_{-\frac{2}{3}}'(y)}{(y-y_1)\kappa_1 p_{-\frac{2}{3}}(y)}+\frac{V(y)}{p_{-\frac{2}{3}}(y)^2}.
\end{eqnarray}
where $V(y)$ for Dirac is given by
\begin{eqnarray}\label{eqn53}
	V_d(y)=-\frac{\sqrt{\lambda}}{2}\sqrt{p_{-\frac{2}{3}}(y)}p_{-\frac{2}{3}}'(y)+\lambda p_{-\frac{2}{3}}(y).
\end{eqnarray}
$V(y)$ for scalar is
\begin{eqnarray}\label{eqn54}
	V_s(y)=p_{-\frac{2}{3}}(y)\Big[\lambda+\frac{2p_{-\frac{2}{3}}(y)}{y^2}-\frac{p_{-\frac{2}{3}}'(y)}{y}\Big]
\end{eqnarray}
and $V(y)$ for electromagnetic perturbation is 
\begin{eqnarray}\label{eqn55}
	V_e(y)=\lambda p_{-\frac{2}{3}}(y).
\end{eqnarray}
We also obtain $\lambda_0$, $S_0$, $V_d(y)$, $V_s(y)$ and $V_e(y)$ for $\omega_q=-1, -1/3$ as given in Appendix A.

The $n$th derivative of Eq. \eqref{eqn50} is obtained as \cite{ChoCornell2010}
\begin{eqnarray}\label{eqn56}
	\eta^{(n+2)}(y)=\lambda_n(y)\eta'(y)+S_n(y)\eta(y),
\end{eqnarray}
where 
\begin{eqnarray}\label{eqn57}
	&&\lambda_n=\lambda'_{n-1}+\lambda_{n-1}\lambda_0+S_{n-1},\cr&&
	S_n=S'_{n-1}+S_0\lambda_{n-1}.
\end{eqnarray}

Expanding $\lambda_n$ and $S_n$ around an arbitrary point $\tilde{y}$ by using Taylor series to use the improved version of AIM proposed in \cite{ChoCornell2010}, we get
\begin{eqnarray}\label{eqn58}
	&&	\lambda_n(y)=\sum_{i=0}^{\infty}c_n^i(y-\tilde{y})^i,\cr&& S_n(y)=\sum_{i=0}^{\infty}d_n^i(y-\tilde{y})^i.
\end{eqnarray}
where $c_n^i$ and $d_n^i$ are the $i$th coefficients in the Taylor series expansion of $\lambda_n$ and $S_n$ respectively. Using the above expressions, Eq. \eqref{eqn57} can be found as 
\begin{eqnarray}\label{eqn59}
	&&c_n^i=(i+1)c_{n-1}^{i+1}+d_{n-1}^{i}+\sum_{k=0}^{i}c_0^kc_{n-1}^{i-k},\cr&& d_n^i=(i+1)d_{n-1}^{i+1}+\sum_{k=0}^{i}d_0^kc_{n-1}^{i-k}.
\end{eqnarray}
So, the quantization condition is obtained as 
\begin{eqnarray}\label{eqn60}
	d_n^0c_{n-1}^0-d_{n-1}^0c_n^0=0.
\end{eqnarray}

By solving the recursion relation \eqref{eqn60}, the QNM frequencies are studied. It is observed that the improved AIM depends on the choice of the expansion point $\tilde{y}$. When $\tilde{y}$ is taken as the peak of the effective potential, the fastest convergence of the AIM is obtained \cite{Barakat2005}.

\subsection{Error Analysis}
In this subsection, we will compare the QNM frequencies derived using the Pad\'e-improved 13th-order WKB method with those obtained using the AIM. We assume that the values obtained from the AIM are accurate for evaluating the relative error. We define the relative error $\varepsilon_e$ as follows

\begin{eqnarray}\label{eqn61}
	\varepsilon_e =\Big|\frac{\omega_{WKB}-\omega_{AIM}}{\omega_{AIM}}\Big|\times100\%.
\end{eqnarray}

Table \ref{tab:qnm_alpha_23} displays the QNM frequencies and corresponding relative errors of the scalar, electromagnetic and Dirac perturbations for $\ell=2$, $\omega_q=-\frac{2}{3}$, $\mathcal{N}=0.01$ and $\Lambda=0.01$ by varying the values of $\hat{\alpha}$, calculated using WKB method and AIM. Similarly, Table \ref{tab:qnm_alpha_13} and Table \ref{tab:qnm_alpha_1} display the results for $\omega_q=-\frac{1}{3}$ and $\omega_q=-1$ respectively. In all cases, the relative error $\varepsilon_e$ is less than 1\%.

\begin{table}[htbp]
	\centering
	\caption{QNMs frequencies for various values of the parameter
		$\hat{\alpha}$ derived using the Pad\'e-improved 13th-order WKB method and the AIM.
		Here, $\ell=2$, $\omega_q=\frac{-2}{3}$, $\mathcal{N}=0.01$ and $\Lambda=0.01$.}
	\label{tab:qnm_alpha_23}
	\begin{tabular}{c c c c}
		$\hat{\alpha}$ &
		13th order WKB &    AIM & Relative Error (\%) \\
		\hline\hline
		\multicolumn{4}{c }{Scalar perturbation} \\ \hline
		0.00		&	0.435413 - 0.0869312$i$	&	0.435410 -0.0868778$i$	&0.0120462\\
		0.02		&	0.419712 - 0.0829737$i$	&	0.419703 -0.0829780$i$ 	&0.00233143\\
		0.04		&	0.404115 - 0.0790833$i$&	0.404117 -0.0790856$i$ 	&0.000740184\\
		\hline\hline
		\multicolumn{4}{c }{Electromagnetic perturbation} \\ \hline
		0.00		&	0.415274 - 0.0848339$i$&	0.415273 -0.0848337$i$ 	&0.000240605\\
		0.02		&	0.400857 - 0.0809836$i$	&	0.400857 -0.0809834$i$ 	&0.0000489051\\
		0.04		&	0.386506 - 0.0772021$i$	&	0.386506 - 0.0772013$i$	&0.000202973\\
		\hline\hline
		\multicolumn{4}{c }{Dirac perturbation} \\ \hline
		0.00		&	0.432767 - 0.0858762$i$	&	0.432929 -0.0847204$i$	&0.264564\\
		0.02		&	0.417554 - 0.081950$i$	&	0.417674 -0.0809544$i$	&0.23573\\
		0.04		&	0.402422 - 0.0780952$i$	&	0.402503 -0.0772524$i$	&0.206584\\
	\end{tabular}
\end{table}

\begin{table}[htbp]
	\centering
	\caption{QNMs frequencies for various values of the parameter
		$\hat{\alpha}$ derived using the Pad\'e-improved 13th-order WKB method and the AIM.
		Here, $\ell=2$, $\omega_q=\frac{-1}{3}$, $\mathcal{N}=0.01$ and $\Lambda=0.01$.}
	\label{tab:qnm_alpha_13}
	\begin{tabular}{c c c c}
		$\hat{\alpha}$ &
		13th order WKB &   AIM & Relative Error (\%)\\
		\hline\hline
		\multicolumn{4}{c }{Scalar perturbation} \\ \hline
		0.00 & 0.451923 - 0.0908737$i$  & 0.451924 -0.0908733$i$ & 0.000233645\\
		0.02 & 0.436586 - 0.0869675$i$ & 0.436586 -0.0869676$i$  & 0.0000224636\\
		0.04 & 0.421367 - 0.0831346$i$  & 0.421367 -0.0831347$i$ &  0.0000232834\\
		\hline\hline
		\multicolumn{4}{c }{Electromagnetic perturbation} \\ \hline
		0.00		&	0.429809 - 0.0887569$i$	&	0.429809 - 0.0887568 $i$	&0.0000227854\\
		0.02		&	0.415768 - 0.0849559$i$	&	0.415767 - 0.0849558$i$	&0.000236825\\
		0.04		&	0.401807 - 0.0812244$i$	&	0.401807 - 0.0812242$i$	&0.0000487883\\
		\hline\hline
		\multicolumn{4}{c }{Dirac perturbation} \\ \hline
		0.00		&	0.448119 - 0.0898792$i$	&	0.448326 -0.0885402$i$	 &0.296488\\
		0.02		&	0.433288 - 0.0860013$i$	&	0.433451 -0.0848242$i$	 &0.269053\\
		0.04		&	0.418554 - 0.0821963$i$&	0.418677 -0.0811748$i$	 &0.241253\\
		
	\end{tabular}
\end{table}

\begin{table}[htbp]
	\centering
	\caption{QNMs frequencies for various values of the parameter
		$\hat{\alpha}$ derived using the Pad\'e-improved 13th-order WKB method and the AIM.
		Here, $\ell=2$, $\omega_q=-1$, $\mathcal{N}=0.01$ and $\Lambda=0.01$.}
	\label{tab:qnm_alpha_1}
	\begin{tabular}{c c c c}
		$\hat{\alpha}$ &
		13th order WKB &        AIM & Relative Error (\%) \\
		\hline\hline
		\multicolumn{4}{c }{Scalar perturbation} \\ \hline
		0.00		&	0.380784 - 0.0787585$i$	&	0.380784 -0.0787588$i$ 	&0.0000771518\\
		0.02		&	0.362417 - 0.0742977$i$	&	0.362414 -0.0742981$i$	&0.000818093\\
		0.04		&	0.343918 - 0.069869$i$	&	0.343915 -0.0698672$i$	&0.000996914\\
		\hline\hline
		\multicolumn{4}{c }{Electromagnetic perturbation} \\ \hline
		0.00		&	0.367229 - 0.0762391$i$	& 0.367228 - 0.0762388$i$ 	&0.000278365\\
		0.02		&	0.350206 - 0.0719539$i$&	0.350205 - 0.0719534$i$	&0.000312719\\
		0.04		&	0.333008 - 0.0677004$i$&	0.333007 - 0.0676993$i$	&0.00043747\\
		\hline\hline
		\multicolumn{4}{c }{Dirac perturbation} \\ \hline
		0.00		&	0.382897 - 0.076926$i$	&	0.382278 -0.0765675$i$	&0.183476\\
		0.02		&	0.364985 - 0.0725665$i$	&	0.364401 -0.0722749$i$ 	&0.175708\\
		0.04		&	0.346908 - 0.0682415$i$	&	0.346362 -0.0680120$i$	&0.167794\\
		
	\end{tabular}
\end{table}

\section{Bending Angle of Light in Curved Background Geometries by Rindler-Ishak Method}
For a relativistic massive particle, consider the gravitational deflection in the weak-field limit of the Letelier geometry with cosmological constant. Also consider the Letelier metric with a cosmological constant $\Lambda > 0$, which is of order $10^{-52}\text{ m}^{-2}$ in cosmology \cite{SultanaKazans2010,Peebles2003,Komatsu2011}, in the static Schwarzschild-like coordinates defined in \eqref{eqn1}. 

For a single particle, the Euler-Lagrange equation with the Lagrangian $\mathcal{L}=-\frac{1}{2}g_{ab}\dot{x}^a\dot{x}^b$ is defined by 
\begin{eqnarray}\label{eqn62}
	\frac{d}{d\lambda}\frac{\partial \mathcal{L}}{\partial \dot{x}^a}-\frac{\partial \mathcal{L}}{\partial x^a}=0,
\end{eqnarray}
where the dot represents differentiation with respect to the affine parameter $\lambda$ which defines the trajectory of a test particle. For the spherically symmetric field, we restrict the orbits of massive particles to the equatorial plane ($\theta=\frac{\pi}{2}$). 
In Eq. \eqref{eqn63}, there are two conserved quantities corresponding to the coordinates $(t, \phi)$: energy $E$ and angular momentum $L$, given by 
\begin{eqnarray}\label{eqn63}
	\dot{t}=\frac{E}{f(r)},\quad  \dot{\phi}=\frac{L}{p(r)},
\end{eqnarray}
where $p(r)=r^2$.
The above conserved quantities $E$ and $L$ can be defined as $E=1/\sqrt{1-v_0^2}$ and $L=b\ v_0/\sqrt{1-v_0^2}$ \cite{Liu2016,Accioly2002,Accioly2003,Crisnejo2018,Jusufi2018,Jusufi2019,JusufiBanerjee2019,HeZhou202} respectively, where $v_0$ denotes the initial velocity of a massive particle. So, impact parameter $b$ is given by $L/E=v_0 b$ for the light $v_0=1$ which is concordant with the usual definition $b=\frac{L}{E}$ \cite{HeZhou202,Sultana2013}. By substituting Eq. \eqref{eqn63} into the $r$-component of the Euler-Lagrange equation Eq. \eqref{eqn62}, we get

\begin{eqnarray}\label{eqn64}
	\Bigl(\frac{dr}{d\lambda}\Bigr)^2=E^2-f(r)\Bigl(1+\frac{L^2}{r^2}\Bigr).
\end{eqnarray}
\begin{figure}
	\centering
	\includegraphics[width=0.7\linewidth]{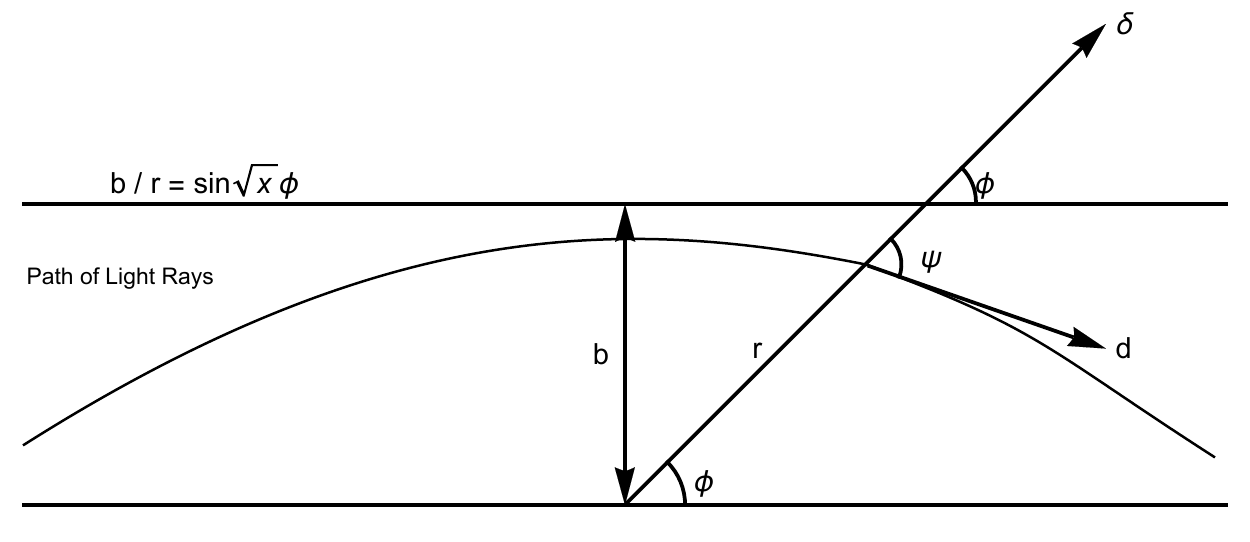}
	\caption{The diagram illustrates photon deflection caused by spacetime curvature around a black hole. We denote $d$ and $\delta$ as the orbital and radial directions, respectively, with $\phi=\text{const.}$ for massive particles, as adapted in \cite{RindlerIshak2007, HeZhou202}. The one-sided bending angle is $\varepsilon=\psi-\phi$.}
	\label{fig:lensing-diagram}
\end{figure}

We can calculate the following orbital equation by changing the variable $u=\frac{1}{r}$ (Kepler problem in classical mechanics) and correspondingly obtain the evolution of the trajectory in the spacetime \eqref{eqn1}:

\begin{eqnarray}\label{eqn65}
	\Big(\frac{du}{d\phi}\Big)^2&=&\frac{1}{b^2}+\frac{\Lambda}{3}-\Bigl(1-\frac{1}{v_0^2}\Bigr)\frac{\hat{\alpha}}{b^2}-\Bigl(1-\frac{1}{v_0^2}\Bigr)\frac{2Mu}{b^2}-\Bigl(1-\frac{1}{v_0^2}\Bigr)\frac{\mathcal{N}u^{3\omega_q+1}}{b^2}\cr&&-(1-\hat{\alpha})u^2+2Mu^3+\mathcal{N}u^{3\omega_q+3}-\Bigl(1-\frac{1}{v_0^2}\Bigr)\frac{\Lambda}{3b^2u^2}.
\end{eqnarray}

It is noted that the above equation leads to the null geodesic if $v_0$ tends to unity \cite{HeZhou202,Sultana2013,Arakida2012}. We know that the value of $\Lambda$ is extremely small, therefore the term $\Lambda u^{-2}$ is taken as first order quantity as discussed in \cite{HeZhou202,Sultana2013}.

On differentiating the above Eq. \eqref{eqn65} with respect to $\phi$, we get a second order non-homogeneous differential equation as 

\begin{eqnarray}\label{eqn66}
	\frac{d^2u}{d\phi^2}+x u&=&3Mu^2+\Big(1-\frac{1}{v_0^2}\Big)\Big(\frac{\Lambda}{3b^2u^3}-\frac{M}{b^2}\Big)-\Big(1-\frac{1}{v_0^2}\Big)(3\omega_q+1)\frac{\mathcal{N}u^{3\omega_q}}{2b^2}\cr&&+(\omega_q+1)\frac{3\mathcal{N}}{2}u^{3\omega_q+2},
\end{eqnarray}
where $x=1-\hat{\alpha}$.
Let $\omega_q=-\frac{2}{3}$, the above equation reduces to 
\begin{eqnarray}\label{eqn67}
	\frac{d^2u}{d\phi^2}+x u=3Mu^2+\Big(1-\frac{1}{v_0^2}\Big)\Big(\frac{\mathcal{N}}{2b^2u^2}+\frac{\Lambda}{3b^2u^3}-\frac{M}{b^2}\Big)+\frac{\mathcal{N}}{2}.
\end{eqnarray}

By applying standard perturbation theory to solve Eq. \eqref{eqn67}, we derive the trajectory of the massive particle up to 2PM order, as discussed in \cite{HeZhou202}, as follows 

\begin{eqnarray}\label{eqn68}
	u=u_0+u_1+u_2.
\end{eqnarray}

Here, $u_0=\frac{\sin\sqrt{x}\phi}{b}$ is the undeflected path of light. $u_1$ and $u_2$ denote the first and second order perturbations, respectively, and they will satisfy the following differential equations

\begin{eqnarray}\label{eqn69}
	\frac{d^2u_1}{d\phi^2}+x u_1=3Mu_0^2+\Bigl(1-\frac{1}{v_0^2}\Bigr)\Bigl(\frac{\Lambda}{3b^2u_0^3}+\frac{\mathcal{N}}{2b^2u_0^2}-\frac{M}{b^2}\Bigr)+\frac{\mathcal{N}}{2},
\end{eqnarray}
and

\begin{eqnarray}\label{eqn70}
	\frac{d^2u_2}{d\phi^2}+x u_2=6Mu_0u_1-\Bigl(1-\frac{1}{v_0^2}\Bigr)\Bigl(\frac{\Lambda u_1}{b^2u_0^4}+\frac{\mathcal{N}u_1}{b^2u_0^3}\Bigr).
\end{eqnarray}

Solving Eqs. \eqref{eqn68} and \eqref{eqn69}, and putting their solutions into Eq. \eqref{eqn67}, the second order perturbation solution can be derived as 

\begin{eqnarray}\label{eqn71}
	u|_{-\frac{2}{3}}&=&\frac{\sin\sqrt{x}\phi}{b}+\frac{M}{2x b^2}\Big(1+\frac{2}{v_0^2}+\cos2\sqrt{x}\phi\Big)+\frac{\mathcal{N}}{2x v_0^2}+\Big(1-\frac{1}{v_0^2}\Big)\frac{b\Lambda}{6x}\frac{\cos^2\sqrt{x}\phi}{\sin\sqrt{x}\phi}\cr&&-\Big(1-\frac{1}{v_0^2}\Big)\frac{\mathcal{N}\cos\sqrt{x}\phi}{2x}\ln\Big|\tan\Big(\frac{\sqrt{x}\phi}{2}\Big)\Big|+\frac{\mathcal{N}M}{4bx^2}\Big(2+\frac{1}{v_0^2}\Big)(\pi-2\phi\sqrt{x})\cos\sqrt{x}\phi\cr&&\cr&&+\frac{3M^2}{16b^3x^2}\Big[2\Big(1+\frac{4}{v_0^2}\Big)(\pi-2\phi\sqrt{x})\cos\sqrt{x}\phi-\sin3\sqrt{x}\phi\Big]\cr&&\cr&&-\frac{(1-v_0^2)M\Lambda}{12v_0^4x^2\sin^2\sqrt{x}\phi}\Big[4-6\cot\sqrt{x}\phi-12v_0^2\sin^2\sqrt{x}\phi-3v_0^2\cot\sqrt{x}\phi\cr&&-2v_0^2\cos2\sqrt{x}\phi\sin^2\sqrt{x}\phi+3(5v_0^2-2)\sin^2\sqrt{x}\phi\cos\sqrt{x}\phi\ln\Big|\cot\Big(\frac{\sqrt{x}\phi}{2}\Big)\Big|\Big]\cr&&+\frac{(1-v_0^2)\mathcal{N}M}{8v_0^4b x^2\sin^3\sqrt{x}\phi}\Big[(1+v_0^2)\sin^22\sqrt{x}\phi-8v_0^2\sin^4\sqrt{x}\phi\ln\Big|\sin\sqrt{x}\phi\Big|\Big],
\end{eqnarray}
where we dropped the second order terms in $\Lambda$, $\mathcal{N}$ and product term of $\Lambda$ and $\mathcal{N}$. Our aim is to explore the first order contributions from $\Lambda$ and $\mathcal{N}$ to the gravitational deflection. If $v_0$ tends to unity, Eq. \eqref{eqn71} approaches the weak field null trajectory \cite{SultanaKazans2010,Sultana2013,IshakRindler2010}.

To obtain the gravitational deflection angle of a massive particle, we employ the invariant formula for the cosine of the angle (defined by $\psi$) between the two coordinate directions $\delta=\delta^a$ and $d=d^a$ as drawn in Fig. \ref{fig:lensing-diagram}, which gives \cite{HeZhou202,RindlerIshak2007}
\begin{eqnarray}\label{eqn72}
	\cos\psi=\frac{g_{ab}d^a\delta^b}{\sqrt{g_{ab}d^ad^b}\sqrt{g_{ab}\delta^a\delta^b}},
\end{eqnarray}
where $d^a=(dr, d\phi)=(A, 1)d\phi$, $\delta^a=(dr, 0)$. For $t=\rm{const.}$ and $\theta=\frac{\pi}{2}$, the spatial metric $g_{ab}$ is induced by Eq. \eqref{eqn1}. The above Eq. \eqref{eqn72} can be written as
\begin{eqnarray}\label{eqn73}
	\cos\psi=\frac{|A(r, \phi)|}{\sqrt{A(r, \phi)^2+\dfrac{g_{\phi\phi}}{g_{rr}}}},
\end{eqnarray}
or,
\begin{eqnarray}\label{eqn74}
	\tan\psi=\frac{\sqrt{\frac{g_{\phi\phi}}{g_{rr}}}}{|A(r, \phi)|},
\end{eqnarray}
where $A(r, \phi)=\frac{dr}{d\phi}$.

From Fig. \ref{fig:lensing-diagram}, the one-sided deflection angle is given by $\varepsilon(\phi)=\psi(\phi)-\phi$ at a general point $(r, \phi)$.
The two-sided deflection angle $\alpha(v_0)=2\varepsilon(0)$ of a massive particle is obtained when $\phi=0$. If $\phi$ tends to zero, some terms in Eq. \eqref{eqn71} are divergent and become unphysical which is similar to earlier literature \cite{Sultana2013}.
The terms containing the factor $\sin^{-1}(\sqrt{x}\phi)$ on the right hand side of Eq. \eqref{eqn71} have been dropped to avoid the unphysical results from the divergence. The value of radial variable $r_b$ at $\phi=0$ is found as 

\begin{eqnarray}\label{eqn75}
	r_b=\frac{v_0^2x b^2}{(1+v_0^2)M}\Big[1-\frac{3\pi (4+v_0^2)}{8(1+v_0^2)}\frac{M}{x b}+\frac{9\pi^2 (4+v_0^2)^2}{64 (1+v_0^2)^2}\frac{M^2}{x^2 b^2}+\mathcal{O}(M^3, \mathcal{N}, \mathcal{N}M)\Big],
\end{eqnarray}
which gives the explicit form of $|A(r_b, 0)|$ for the observer of the massive particle and hence, we have 
\begin{eqnarray}\label{eqn76}
	\frac{1}{|A|}&=&\frac{(1+v_0^2)^2M^2}{x^{\frac{5}{2}}v_0^4b^3}\Big[1+\frac{3\pi(4+v_0^2)}{4(1+v_0^2)}\frac{M}{x b}+(2+\frac{1}{v_0^2})\frac{M\mathcal{N}}{2x^2}+\Big(7+\frac{16}{v_0^2}-\frac{9\pi^2(4+v_0^2)^2}{4(1+v_0^2)^2}\Big)\frac{3M^2}{16x^2 b^2}\cr&&\cr&&-\frac{3\pi}{8}\frac{(4+v_0^2)(1+2v_0^2)}{v_0^2(1+v_0^2)x^3 }\frac{M^2\mathcal{N}}{x^3b}-\frac{9\pi}{64}\frac{(4+v_0^2)(7v_0^2+16)}{v_0^2(1+v_0^2)}\frac{M^3}{x^3b^3}\cr&&\cr&&+\frac{27\pi^2}{128}\frac{(4+v_0^2)^2(2v_0^2+1)}{v_0^2(1+v_0^2)^2}\frac{M^3\mathcal{N}}{x^4b^2}\Big].
\end{eqnarray}

Substituting Eqs. \eqref{eqn75} and \eqref{eqn76} into the Eq. \eqref{eqn74}, we obtain the gravitational deflection angle given by

\begin{eqnarray}\label{eqn77}
	2\varepsilon(v_0)|_{-\frac{2}{3}}&\approx&2\Big(1+\frac{1}{v_0^2}\Big)\frac{M}{x b}+\frac{3\pi}{4}\Big(1+\frac{4}{v_0^2}\Big)\frac{M^2}{x^2b^2}-\frac{v_0^2}{3(1+v_0^2)}\frac{\Lambda b^3}{M}+\frac{v_0^2(4+v_0^2)\pi}{8(1+v_0^2)^2x}\Lambda b^2\cr&&\cr&&-\Big[\frac{1}{3x}+\frac{(7v_0^2+16)}{16(1+v_0^2)}-\frac{9\pi^2}{128}\frac{v_0^2(4+v_0^2)^2}{(1+v_0^2)^3}\Big]\frac{M\Lambda b}{x^2} +\Big[\frac{15\pi}{128}\frac{(7v_0^2+16)(4+v_0^2)}{(1+v_0^2)^2}\cr&&\cr&&-\frac{63\pi^3}{256}\frac{v_0^2(4+v_0^2)^3}{(1+v_0^2)^4}\Big]\frac{M^2\Lambda}{x^3}-\frac{\mathcal{N}b}{x}+\Big[\Big(2+\frac{1}{v_0^2}\Big)\Big(1+\frac{1}{v_0^2}\Big)-\frac{3}{16}(7+\frac{16}{v_0^2})\cr&&\cr&&+\frac{9\pi^2}{16}\frac{(4+v_0^2)^2}{(1+v_0^2)^2}-(1+\frac{1}{v_0^2})\frac{1}{x}\Big]\frac{M^2\mathcal{N}}{x^3 b}.
\end{eqnarray}

If $v_0$ tends to unity, Eq. \eqref{eqn77} reduces to the weak-field deflection angle of the Letelier BH with $\Lambda$ surrounded by the quintessence-like field as follows:

\begin{eqnarray}\label{eqn78}
	2\varepsilon(1)|_{-\frac{2}{3}}&\approx&\frac{4M}{x b}+\frac{15\pi}{4}\frac{M^2}{x^2b^2}-\frac{\Lambda b^3}{6M}+\frac{5\pi}{32}\frac{\Lambda b^2}{x}-\Big[\frac{1}{3x}+\frac{23}{32}-\frac{225\pi^2}{1024}\Big]\frac{M\Lambda b}{x^2}\cr&&\cr&& +\Big[\frac{1725\pi}{512}-\frac{7875\pi^3}{4096}\Big]\frac{M^2\Lambda}{x^3}-\frac{\mathcal{N}b}{x}+\Big[\frac{225\pi^2}{64}-\frac{2}{x}\Big]\frac{M^2\mathcal{N}}{x^3 b}.
\end{eqnarray}
In the absence of quintessence field parameter $\mathcal{N}$, Cos parameter $\hat{\alpha}$, and second order contribution containing the factor $M\Lambda$, Eq. \eqref{eqn77} reduces to the deflection angle of weak-field Schwarzschild-de Sitter black hole as 

\begin{eqnarray}\label{eqn79}
	2\varepsilon(1)|_{-\frac{2}{3}}&=&\frac{4M}{ b}+\frac{15\pi}{4}\frac{M^2}{b^2}-\frac{\Lambda b^3}{6M}+\frac{5\pi}{32}\Lambda b^2-\Big[\frac{101}{96}-\frac{225\pi^2}{1024}\Big]M\Lambda b\cr&&\cr&& +\Big[\frac{1725\pi}{512}-\frac{7875\pi^3}{4096}\Big]M^2\Lambda,
\end{eqnarray}
which is consistent with the earlier paper \cite{SultanaKazans2010,Sultana2013,HeZhou202}.
If cosmological constant $\Lambda$, the Cos parameter $\hat{\alpha}$ and quintessence field parameter $\mathcal{N}$ tend to zero, the Eq. \eqref{eqn77} reduces to
\begin{eqnarray}\label{eqn80}
	2\varepsilon(v_0)|_{Schw}=2\Big(1+\frac{1}{v_0^2}\Big)\frac{M}{b}+\frac{3\pi}{4}\Big(1+\frac{4}{v_0^2}\Big)\frac{M^2}{b^2},
\end{eqnarray}
which is the massive particle deflection angle of Schwarzschild black hole up to second order through different methods \cite{Accioly2002,Accioly2003,Crisnejo2018,Jusufi2018,JusufiBanerjee2019,Crisnejo2019,Pang2019,HeLin2016,HeLin2017,Li2020,Jia2020,CrisnejoGalloVillanueva2019,LiJia2020}.

The second order perturbation solutions for $\omega_q=-\frac{1}{3}$ and $\omega_q=-1$, along with their corresponding deflection angles, for the Letelier BH with cosmological constant surrounded by the quintessence-like field, are given in Appendix B. It is also noted that the same results of Eqs. \eqref{eqn78} and \eqref{eqn79} are derived for $\omega_q=-\frac{1}{3}$ and $\omega_q=-1$ when $x$ and $\tilde{\beta}$ tend to unity as shown in Appendix B.
\section{Velocity corrections}
In this section, we analyse the effect of velocity correction due to the deviation of initial velocity $v_0$ of a relativistic massive particle from the speed of light on the deflection angle of massive particles in the Letelier spacetime with cosmological constant. From Eqs. \eqref{eqn77} and \eqref{eqn78}, we have

\begin{eqnarray}\label{eqn81}
	\Delta_M(v_0)=\Big(\frac{1}{v_0^2}-1\Big)\frac{2M}{x b},\qquad
	\Delta_{M^2}(v_0)=\Big(\frac{1}{v_0^2}-1\Big)\frac{3\pi M^2}{x^2 b^2},
\end{eqnarray}
\begin{eqnarray}\label{eqn82}
	\Delta_{\Lambda_1}(v_0)=\Big(\frac{1-v_0^2}{1+v_0^2}\Big)\frac{\Lambda b^3}{6M},\qquad
	\Delta_{\Lambda_2}(v_0)=-\frac{(5-6v_0^2+v_0^4)\pi}{32(1+v_0^2)^2x}\Lambda b^2,
\end{eqnarray}

\begin{eqnarray}\label{eqn83}
	\Delta_{\Lambda_3}(v_0)=\Big[\frac{9\pi^2}{8}\frac{v_0^2(4+v_0^2)^2}{(1+v_0^2)^3}-\frac{(7v_0^2+16)}{(1+v_0^2)}-\frac{225\pi}{32}+\frac{23}{2}\Big]\frac{M\Lambda b}{16x^2},
\end{eqnarray}
\begin{eqnarray}\label{eqn84}
	\Delta_{\Lambda_4}(v_0)=\Bigg[\frac{5(4+v_0^2)(7v_0^2+16)}{(1+v_0^2)^2}-\frac{21\pi^2v_0^2(4+v_0^2)^3}{2(1+v_0^2)^4}-\frac{575}{4}+\frac{2625\pi^2}{32}\Bigg]\frac{3\pi M^2\Lambda}{128x^3},                                                     
\end{eqnarray}

\begin{eqnarray}\label{eqn85}
	\Delta_{\mathcal{N}}(v_0)&=&\Bigg[(1+\frac{1}{v_0^2})(2+\frac{1}{v_0^2})+\frac{9\pi^2(4+v_0^2)^2}{16(1+v_0^2)^2}-\frac{3}{16}(7+\frac{16}{v_0^2})-(1+\frac{1}{v_0^2})\frac{1}{x}\cr&&\cr&&-\frac{225\pi^2}{64}+\frac{2}{x}\Bigg]\frac{M^2\mathcal{N}}{x^3 b},
\end{eqnarray}

where $\Delta_M(v_0)$ and $\Delta_{M^2}(v_0)$ are respectively the first and second order velocity corrections of the Schwarzschild contributions to the deflection angle. The velocity corrections due to $\Lambda$-induced contributions to the deflection angle are $\Delta_{\Lambda_1}(v_0)$, $\Delta_{\Lambda_2}(v_0)$, $\Delta_{\Lambda_3}(v_0)$ and $\Delta_{\Lambda_4}(v_0)$. Also, the velocity correction due to $\mathcal{N}$-induced contributions to the deflection angle is $\Delta_{\mathcal{N}}(v_0)$. Similarly, the velocity corrections for $\omega_q=-\frac{1}{3}$ and $\omega_q=-1$ are given in Appendix B and it is noticed that the same results of Eqs. \eqref{eqn81} and \eqref{eqn82} are derived when $x$ and $\tilde{\beta}$ tend to unity. 

\begin{figure}[h!]
	\centering
	\includegraphics[width=400pt,height=400pt]{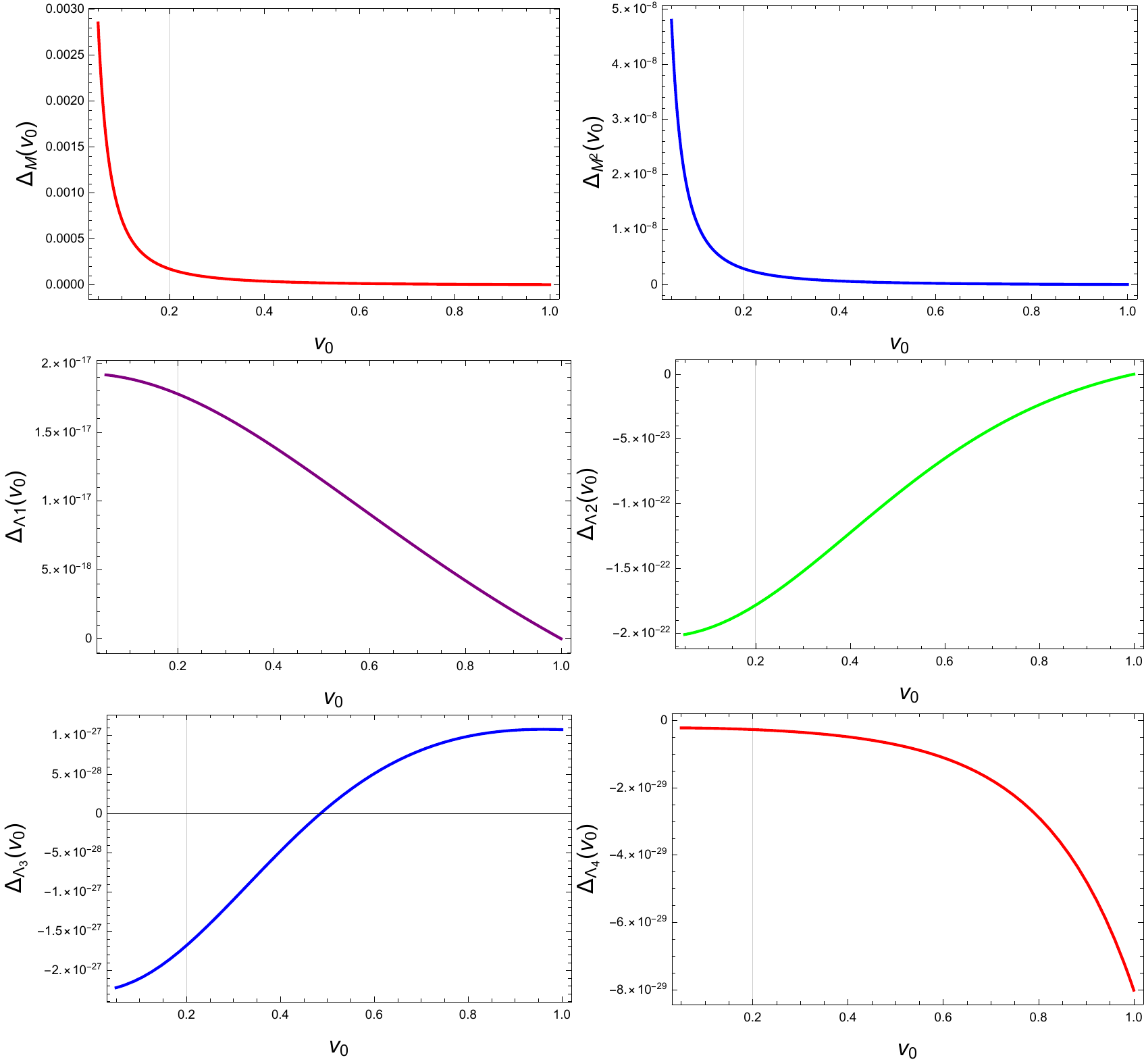}
	\caption{The velocity corrections for SgrA* as the lens system are plotted, with $M=4.2\times10^6M_{\odot}$, $b=R_E=5.74\times10^{-5}$kpc and $\Lambda=1.29\times10^{-52}m^{-2}$.}
	\label{fig:New_Corrected_V_C_SgrA}
\end{figure}

\begin{figure}
	\centering
	\includegraphics[width=1\linewidth]{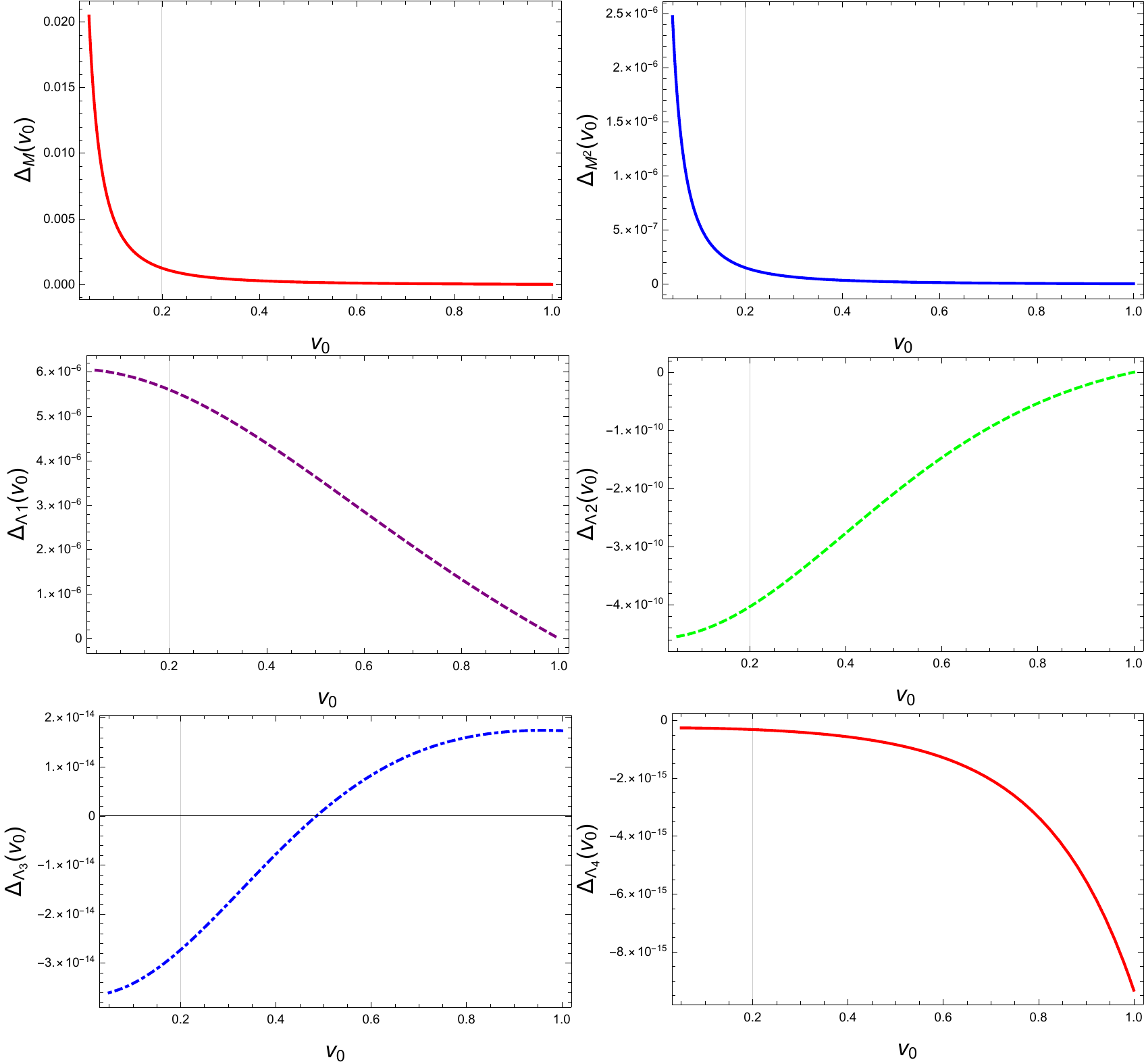}
	\caption{The $\Lambda$-dependent velocity corrections for the galaxy cluster Abell 2219L as the lens system are plotted, with  $M=4.53\times10^{13}M_{\odot}$, $b=R_E=86.3$ kpc and $\Lambda=1.29\times10^{-52}m^{-2}$.}
	\label{fig:New_Corrected _V _C _ Abell}
\end{figure}
\begin{figure}
	\centering
	\includegraphics[width=0.55\linewidth]{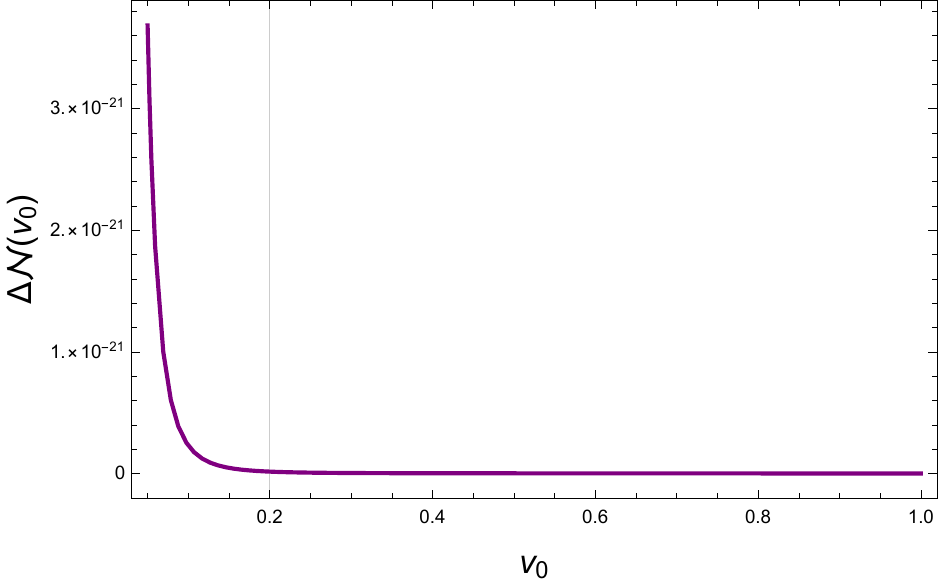}
	\caption{The $\mathcal{N}$-dependent velocity correction is plotted for SgrA* as the lens system, with $M=4.2\times10^6M_{\odot}$, $b=R_E=5.74\times10^{-5}$kpc, $\Lambda=1.29\times10^{-52}m^{-2}$ and $\mathcal{N}=10^{-30}m^{-1}$.}
	\label{fig:New_Corrected_V_C_due to N_SgrA}
\end{figure}
\begin{figure}[htbp]
	\centering
	\includegraphics[width=0.55\linewidth]{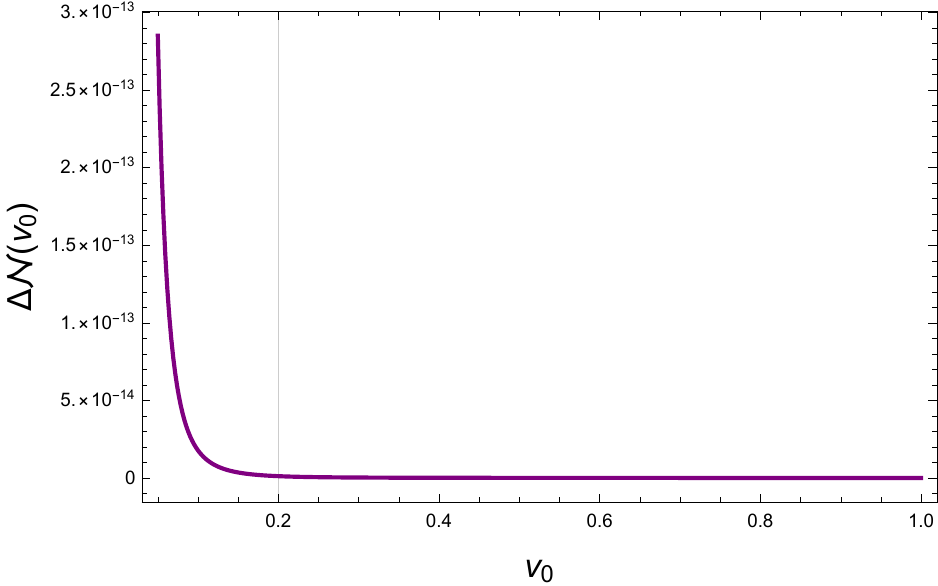}
	\caption{The $\mathcal{N}$-dependent velocity correction is plotted for Abell 2219L serving as the lens system, with $M=4.53\times10^{13}M_{\odot}$, $b=R_E=86.3$ kpc, $\Lambda=1.29\times10^{-52}m^{-2}$ and $\mathcal{N}=10^{-30}m^{-1}$.}
	\label{fig:New_Corrected_V_C_due to N_Abell}
\end{figure}

Consider $\Lambda=1.29\times10^{-52}  \text{m}^{-2}$ (from supernova-redshift radiation and the cosmic microwave background radiation \cite{HeZhou202,SultanaKazans2010}) and $M=4.2\times10^6M_{\odot}$ (mass of SgrA* black hole \cite{HeZhou202,Chatzopoulos2015,Parsa2017,Bland-Hawthorn2016}) to measure their magnitude. The Einstein radius $R_E=5.74\times10^{-5}$ kpc acts as the impact parameter $b$ of SgrA* in the case of $D_L=D_{LS}$, where $D_L=8.2$ kpc \cite{HeZhou202,Parsa2017,Bland-Hawthorn2016,McMillan2017} and $D_{LS}$ are respectively the angular-diameter distances between the lens and the observer on Earth, and the lens and the source. In Fig. \ref{fig:New_Corrected_V_C_SgrA}, the velocity correction for the massive particles plays as a function of the initial velocity $v_0$. The initial velocity $v_0$ of a particle greater than 0.05 is taken as relativistic for an easier understanding. 

Due to advances in astronomical measurement techniques over the past decade, the high-accuracy angular measurements of 1--10 $\mu \text{arcsec}$ ($\mu$as) were achieved by astronomical programs such as the STEP (the Search for Terrestrial Exo-Planet) mission \cite{HeZhou202,Chen2014,Li2015}, SIM (the Space Interferometry) mission \cite{HeZhou202,Laskin2006,Shao2009}, the GAIA mission \cite{HeZhou202,Perryman2001,Mignard2007,Prusti2016}, and the NEAT (Nearly Earth Astrometric Telescope) mission \cite{HeZhou202,Malbet2012,F.Malbet2014,Malbet2014}. For SgrA* as a lens, the chance of detection of velocity corrections by the NEAT mission to the Schwarzschild contributions to the deflection angle for a relatively massive particle ($0.05\le v_0\le 0.999$) is very high. But this chance of detection is negligible when $v_0$ approaches the speed of light. Also, the detection of the velocity corrections due to the $\Lambda$-induced contributions to the deflection angle for SgrA* is impossible, as their magnitudes are very much less than $0.05\ \mu$as ($\sim 2.42\times10^{-13}$ rad). For the galaxy cluster Abell 2219L \cite{HeZhou202,Allen1998} ($M=4.53\times10^{13}M_{\odot}$ and $b=86.3$ kpc \cite{HeZhou202,SultanaKazans2010}) as shown in Fig. \ref{fig:New_Corrected _V _C _ Abell}, the magnitudes of relativistic velocity corrections to the $\Lambda$-induced contribution to the deflection angle are larger than NEAT’s accuracy when $v_0$ approaches 1. The main contribution to the velocity corrections due to $\Lambda$-induced is $\Delta_{\Lambda_1}(v_0)\approx125.2\ \mu$as for the massive particle with $x=0.98$ and $v_0=0.9999$, with Abell 2219L serving as lens. Also, the velocity correction $\Delta_{\Lambda_2}(v_0)$ is detectable as shown in Fig. \ref{fig:New_Corrected _V _C _ Abell} for a relativistic massive particle with $x=0.98$ and $v_0=0.9999$ ($v_0\le0.998$) for the Abell 2219L as the lens through the NEAT telescope. But $\Delta_{\Lambda_3}$ and $\Delta_{\Lambda_4}$ velocity corrections cannot be detectable through the NEAT telescope as their values are very much smaller than $0.05\ \mu$as when the Abell 2219L is the lens. Moreover, the $\mathcal{N}$-induced contribution to the deflection angle is undetectable with the NEAT telescope when the Abell 2219L is the lens, with $x=0.98$ and $v_0=0.999$. 
Moreover, the graphs of the $\mathcal{N}$-induced velocity corrections for the SgrA* and Abell 2219L lens systems are shown in Fig. \ref{fig:New_Corrected_V_C_due to N_SgrA} and Fig. \ref{fig:New_Corrected_V_C_due to N_Abell}, respectively. In both cases, the magnitudes of the velocity corrections are less than $0.05\ \mu$as and therefore cannot be detected with the NEAT telescope as shown in Tables 4 and 5.

\begin{sidewaystable}[p]
	\vspace{15cm}
	\centering
	
	\caption{Numerical values of velocity corrections in $\mu\text{as}$ for different values of $v_0$, with $x=0.98$ and $\mathcal{N}=10^{-30} m^{-1}$ fixed, when Abell 2219L is a lens.}
	\label{tab:expansion_coefficients_SgrA}
	
	\renewcommand{\arraystretch}{1.3}
	\setlength{\tabcolsep}{8pt}
	
	\begin{tabular}{cccccccc}
		\hline
		$v_0$ & $\Delta_M$ & $\Delta_{M^2}$ & $\Delta_{\Lambda_1}$
		& $\Delta_{\Lambda_2}$ & $\Delta_{\Lambda_3}$
		& $\Delta_{\Lambda_4}$ & $\Delta_{\mathcal{N}}$ \\
		\hline
		0.1 & $1.4593\times10^{8}$ & $2.4571\times10^{3}$ & $3.8943\times10^{-6}$ & $-4.0495\times10^{-11}$ & $-4.3453\times10^{-16}$ & $-4.7816\times10^{-19}$ & $4.7368\times10^{-11}$ \\
		0.2 & $3.5376\times10^{7}$ & $5.9566\times10^{2}$ & $3.6674\times10^{-6}$ & $-3.6813\times10^{-11}$ & $-3.4736\times10^{-16}$ & $-5.6241\times10^{-19}$ & $3.0949\times10^{-12}$ \\
		0.5 & $4.422\times10^{6}$ & $7.4457\times10^{1}$ & $2.3838\times10^{-6}$ & $-1.9066\times10^{-11}$ & $1.5466\times10^{-17}$ & $-1.4825\times10^{-18}$ & $2.0516\times10^{-13}$ \\
		0.9 & $3.4575\times10^{5}$ & $5.8217$ & $4.1705\times10^{-7}$ & $-2.032\times10^{-12}$ & $2.1982\times10^{-16}$ & $-9.8446\times10^{-18}$ & $3.0844\times10^{-14}$ \\
		0.9999 & $2.9485\times10^{2}$ & $4.9645\times10^{-3}$ & $3.9732\times10^{-10}$ & $-1.6727\times10^{-15}$ & $2.2121\times10^{-16}$ & $-1.6522\times10^{-17}$ & $8.0522\times10^{-15}$ \\
		$\dfrac{999999}{1000000}$ & $2.948$ & $4.9638\times10^{-5}$ & $3.973\times10^{-12}$ & $-1.6724\times10^{-17}$ & $2.2121\times10^{-16}$ & $-1.653\times10^{-17}$ & $8.0316\times10^{-15}$ \\
		\hline
	\end{tabular}
	
	\vspace{3cm}
	
	\captionof{table}{Numerical values of velocity corrections in $\mu\text{as}$ for different values of $v_0$, with $x=0.98$ and $\mathcal{N}=10^{-30} m^{-1}$ fixed, when Abell 2219L is a lens.}
	\label{tab:expansion_coefficients_second}
	\vspace{0.5cm}
	\begin{tabular}{cccccccc}
		\hline
		$v_0$ & $\Delta_M$ & $\Delta_{M^2}$ & $\Delta_{\Lambda_1}$
		& $\Delta_{\Lambda_2}$ & $\Delta_{\Lambda_3}$
		& $\Delta_{\Lambda_4}$ & $\Delta_{\mathcal{N}}$ \\
		\hline
		0.1 & $1.0469\times10^{9}$ & $1.2645\times10^{5}$ & $1.2271\times10^{6}$ & $-9.1539\times10^{1}$ & $-7.0464\times10^{-3}$ & $-5.5625\times10^{-5}$ & $3.6651\times10^{-3}$ \\
		0.2 & $2.5378\times10^{8}$ & $3.0655\times10^{4}$ & $1.1556\times10^{6}$ & $-8.3214\times10^{1}$ & $-5.6329\times10^{-3}$ & $-6.5426\times10^{-5}$ & $2.3947\times10^{-4}$ \\
		0.5 & $3.1723\times10^{7}$ & $3.8318\times10^{3}$ & $7.5113\times10^{5}$ & $-4.3097\times10^{1}$ & $2.508\times10^{-4}$ & $-1.7246\times10^{-4}$ & $1.5874\times10^{-5}$ \\
		0.9 & $2.4804\times10^{6}$ & $2.9961\times10^{2}$ & $1.3141\times10^{5}$ & $-4.5933$ & $3.5646\times10^{-3}$ & $-1.1452\times10^{-3}$ & $2.3866\times10^{-6}$ \\
		0.9999 & $2.1152\times10^{3}$ & $2.5549\times10^{-1}$ & $1.252\times10^{2}$ & $-3.7812\times10^{-3}$ & $3.5873\times10^{-3}$ & $-1.922\times10^{-3}$ & $6.2304\times10^{-7}$ \\
		$\dfrac{999999}{1000000}$ & $2.1149\times10^{1}$ & $2.5546\times10^{-3}$ & $1.2519$ & $-3.7804\times10^{-5}$ & $3.5872\times10^{-3}$ & $-1.923\times10^{-3}$ & $6.2145\times10^{-7}$ \\
		\hline
	\end{tabular}
	
\end{sidewaystable}

We have the following numerical examples for the massive particle deflection angle to discuss our main result given in Eq. \eqref{eqn77}:

\begin{itemize}
	\item The total bending angle for the massive particle is approximately $2.948\text{ as}$ and $19.89\text{ as}$ for SgrA* ($M=4.2\times 10^6 M_{\odot}$, $b=5.74\times 10^{-5}\text{ kpc}$) \cite{HeZhou202} and the Abell 2219L ($M=4.53\times 10^{13} M_{\odot}$, $b=86.3\text{ kpc}$) \cite{HeZhou202}, respectively, when serving as the gravitational lens, with $x=0.98$, $v_0\approx1-1.0\times10^{-6}$ \cite{Kalbeisch1979,Alvarez2012,Adamson2015,Adam2012} and $\mathcal{N}=10^{-30}m^{-1}$. The main contribution from $\Lambda$ is $3.97\times10^{-12}\text{ as}$ and $1.25\text{ as}$, respectively.
	\item In our universe, hypervelocity celestial bodies are abundant \cite{Zheng2014,Boubert2020}. For the test particle of a small interstellar object with $v_0=0.1, x=0.98,$ and $\mathcal{N}=10^{-30}m^{-1}$, the total bending angle is approximately $148.87\text{ as}$ and $1068.07\text{ as}$ for SgrA* ($M=4.2\times 10^6 M_{\odot}$, $b=5.74\times 10^{-5}\text{ kpc}$) and the Abell 2219L ($M=4.53\times 10^{13} M_{\odot}$, $b=86.3\text{ kpc}$) as the lens, respectively. The main contribution of $\Lambda$ is $7.87\times10^{-14}\text{ as}$ and $2.48\times10^{-2}\text{ as}$, respectively.
	\item The main contribution of $\mathcal{N}$ when $v=0.9999$, $x=0.98$ and $\mathcal{N}=10^{-30}m^{-1}$  for the massive particle to the bending angle is $3.72\times10^{-10} \text{as}$  and $5.60\times10^{-4}\text{as}$ with the lenses SgrA* and Abell 2219L, respectively.
	
\end{itemize}
\section{Conclusion}
In this work, we investigate the scalar, Dirac and electromagnetic field perturbations of the Letelier BH with a cosmological constant surrounded by a quintessence-like field using the Teukolsky master equation expressed in the Newman-Penrose formalism. By reducing the radial part of the solution into a Schr$\ddot{\text{o}}$dinger-like equation, the corresponding effective potentials have been derived. For different values of $\omega_q$, the graphs of effective potentials versus radial coordinate for scalar, Dirac and electromagnetic perturbations decrease with increasing value of $\hat{\alpha}$. We also observe that the effective potential graphs for all perturbations follow the inequality:
$V_s(r)(\omega_q=-1)\textless V_s(r)(\omega_q=-2/3)\textless V_s(r)(\omega_q=-1/3), s=0,1/2,1$ for the set of black hole parameters.
 The QNMs of the scalar, Dirac and electromagnetic field perturbations using the 13th order improved Pade WKB approximation and AIM have been calculated. Increasing the values of $\hat{\alpha}$ for $\omega_q=-2/3, -1/3, -1$ the oscillation frequencies and the absolute values of damping rates of the black hole decreases for all perturbatios. It is noted that the relative error is less than $1\%$, indicating the accuracy of both methods used for the QNM frequencies of the black hole.

We also calculated the weak gravitational lensing of a massive particle of the black hole using the Rindler-Ishak method for different values of $\omega_q$.  Equation \eqref{eqn77} gives the deflection angle of the black hole for $\omega_q=-2/3$, up to the 2PM order.
It is noted from this method that the values of $\hat{\alpha}$, $\Lambda$ and $\mathcal{N}$ involve in the orbital equation of the massive particle and contribute to its weak deflection angle. Ignoring the contriutions from $\hat{\alpha}$ and $\mathcal{N}$, our finding is consistent with the second order Schwarzschild-de Sitter deflection angle of the massive particle derived in earlier papers. If the velocity of the massive particle tends to the speed of light with $\hat{\alpha}=0$ and $\mathcal{N}=0$, the result is agreement with the earlier literature \cite{HeZhou202}. We also discuss particle's initial velocity correctional effects deviation from speed of the light on the first and second order Schwarzschild contributions, $\Lambda$-induced contributions and $\mathcal{N}$-induced contributions to the weak deflection angle.
We explore how the weak deflection angle of light is modified by corrections from the particle's initial velocity alongwith the first and second orders of Schwarzschild contributions as well as additional contributions driven by $\Lambda$ and $\mathcal{N}$. Unlike the deflection angle produced by a galactic central supermassive black hole, $\Lambda$-induced corrections to the weak deflection angle are detectable with current instrumentation when a galaxy cluster acts as the lens.

\appendix
\section*{Appendix A}
For $\omega_q=-1$:
\begin{eqnarray}\label{eqn88}
	p_{-1}(y)^2\psi''(y)+p_{-1}(y)p_{-1}'(y)\psi'(y)+(\omega^2-V(y))\psi(y)=0,
\end{eqnarray}
where, 
\begin{eqnarray}\label{eqn89}
	p_{-1}(y)=(1-\hat{\alpha})y^2-2My^3-\mathcal{N}-\frac{\Lambda}{3}.
\end{eqnarray}
Also we obtain following equations:
\begin{eqnarray}\label{eqn90}
	\lambda_0=\frac{2i\omega}{(y-y_1)\kappa_1}+\frac{2i\omega-p_{-1}'(y)}{p_{-1}(y)},
\end{eqnarray}
\qquad and 
\begin{eqnarray}\label{eqn91}
	S_0=\frac{\omega^2}{(y-y_1)^2\kappa_1^2}-\frac{i\omega}{(y-y_1)^2\kappa_1}+\frac{2\omega^2}{(y-y_1)\kappa_1 p_{-1}(y)}+\frac{i\omega p_{-1}'(y)}{(y-y_1)\kappa_1 p_{-1}(y)}+\frac{V(y)}{p_{-1}(y)^2}.
\end{eqnarray}
where $V(y)$ for Dirac is given by
\begin{eqnarray}\label{eqn92}
	V_{1/2}(y)=-\frac{\sqrt{\lambda}}{2}\sqrt{p_{-1}(y)}p_{-1}'(y)+\lambda p_{-1}(y).
\end{eqnarray}
$V(y)$ for scalar is
\begin{eqnarray}\label{eqn93}
	V_0(y)=p_{-1}(y)\Big[\lambda+\frac{2p_{-1}(y)}{y^2}-\frac{p_{-1}'(y)}{y}\Big]
\end{eqnarray}
and $V(y)$ for electromagnetic perturbation is 
\begin{eqnarray}\label{eqn94}
	V_1(y)=\lambda p_{-1}(y).
\end{eqnarray}

For $\omega_q=-\frac{1}{3}$:
\begin{eqnarray}\label{eqn95}
	p_{-\frac{1}{3}}(y)^2\psi''(y)+p_{-\frac{1}{3}}(y)p_{-\frac{1}{3}}'(y)\psi'(y)+(\omega^2-V(y))\psi(y)=0,
\end{eqnarray}
where, 
\begin{eqnarray}\label{eqn96}
	p_{-\frac{1}{3}}(y)=(1-\hat{\alpha})y^2-2My^3-\mathcal{N}y^2-\frac{\Lambda}{3}.
\end{eqnarray}
Also we obtain following equations:
\begin{eqnarray}\label{eqn97}
	\lambda_0=\frac{2i\omega}{(y-y_1)\kappa_1}+\frac{2i\omega-p_{-\frac{1}{3}}'(y)}{p_{-\frac{1}{3}}(y)},
\end{eqnarray}
\qquad and 
\begin{eqnarray}\label{eqn98}
	S_0=\frac{\omega^2}{(y-y_1)^2\kappa_1^2}-\frac{i\omega}{(y-y_1)^2\kappa_1}+\frac{2\omega^2}{(y-y_1)\kappa_1 p_{-\frac{1}{3}}(y)}+\frac{i\omega p_{-\frac{1}{3}}'(y)}{(y-y_1)\kappa_1 p_{-\frac{1}{3}}(y)}+\frac{V(y)}{p_{-\frac{1}{3}}(y)^2}.
\end{eqnarray}
where $V(y)$ for Dirac is given by
\begin{eqnarray}\label{eqn99}
	V_{1/2}(y)=-\frac{\sqrt{\lambda}}{2}\sqrt{p_{-\frac{1}{3}}(y)}p_{-\frac{1}{3}}'(y)+\lambda p_{-\frac{1}{3}}(y).
\end{eqnarray}
$V(y)$ for scalar is
\begin{eqnarray}\label{eqn100}
	V_0(y)=p_{-\frac{1}{3}}(y)\Big[\lambda+\frac{2p_{-\frac{1}{3}}(y)}{y^2}-\frac{p_{-\frac{1}{3}}'(y)}{y}\Big]
\end{eqnarray}
and $V(y)$ for electromagnetic perturbation is 
\begin{eqnarray}\label{eqn101}
	V_1(y)=\lambda p_{-\frac{1}{3}}(y).
\end{eqnarray}

\section*{Appendix B}

For $\omega_q=-\frac{1}{3}$, the solution of Eq. \eqref{eqn66} using the standard perturbation theory analysis up to 2PM is given by

\begin{eqnarray}\label{eqn102}
	u|_{-\frac{1}{3}}&=&\frac{\sin\sqrt{\tilde{\beta}}\phi}{b}+\frac{M}{2\tilde{\beta}b^2}\Big(1+\frac{2}{v_0^2}+\cos2\sqrt{\tilde{\beta}}\phi\Big)+\Big(1-\frac{1}{v_0^2}\Big)\frac{\Lambda b\cos^2\sqrt{\tilde{\beta}}\phi}{6\tilde{\beta}\sin\sqrt{\tilde{\beta}}\phi}+\Big(1-\frac{1}{v_0^2}\Big)\frac{\Lambda M}{2\tilde{\beta}^2}\cr&&+\frac{3M^2}{16\tilde{\beta}^2b^3}\Big[2\Big(1+\frac{4}{v_0^2}\Big)(\pi-2\phi\sqrt{\tilde{\beta}})\cos\sqrt{\tilde{\beta}}\phi-\sin3\sqrt{\tilde{\beta}}\phi\Big]+\Big(1-\frac{1}{v_0^2}\Big)\frac{\Lambda M}{6\tilde{\beta}^2}\cos2\sqrt{\tilde{\beta}}\phi\cr&&-\frac{(1-v_0^2)\Lambda M}{24\tilde{\beta}v_0^4\sin^2\sqrt{\tilde{\beta}}\phi}\Big[3(1-3v_0^2)\sin\sqrt{\tilde{\beta}}\phi-3(1-v_0^2)\sin3\sqrt{\tilde{\beta}}\phi\cr&&+(2-v_0^2)(4-3\sin\sqrt{\tilde{\beta}}\phi\cos\sqrt{\tilde{\beta}}\phi)\ln\Big|\cot\Big(\frac{\sqrt{\tilde{\beta}}\phi}{2}\Big)\Big|\Big],
\end{eqnarray}
where $\tilde{\beta}=1-\hat{\alpha}-\mathcal{N}$.

The total deflection angle is given by
\begin{eqnarray}\label{eqn103}
	2\varepsilon(v_0)|_{-\frac{1}{3}}&\approx&2\Big(1+\frac{1}{v_0^2}\Big)\frac{M}{x b}+\frac{3\pi}{4}\Big(1+\frac{4}{v_0^2}\Big)\frac{M^2}{x^2b^2}-\frac{v_0^2}{3(1+v_0^2)}\frac{\Lambda b^3}{M}+\frac{v_0^2(4+v_0^2)\pi}{8(1+v_0^2)^2x}\Lambda b^2\cr&&\cr&&-\Big[\frac{1}{3x}+\frac{(7v_0^2+16)}{16(1+v_0^2)}-\frac{9\pi^2}{128}\frac{v_0^2(4+v_0^2)^2}{(1+v_0^2)^3}\Big]\frac{M\Lambda b}{x^2} +\Big[\frac{15\pi}{128}\frac{(7v_0^2+16)(4+v_0^2)}{(1+v_0^2)^2}\cr&&\cr&&-\frac{63\pi^3}{256}\frac{v_0^2(4+v_0^2)^3}{(1+v_0^2)^4}\Big]\frac{M^2\Lambda}{x^3}.
\end{eqnarray}

Substituting $\hat{\alpha}=0$, $\Lambda=0$, and $\mathcal{N}=0$ into Eq. \eqref{eqn103}, we obtain the second-order Schwarzschild deflection angle for light and for massive particles:
\begin{eqnarray}\label{eqn104}
	2\varepsilon(v_0)|_{Schw}=2\Big(1+\frac{1}{v_0^2}\Big)\frac{M}{b}+\frac{3\pi}{4}\Big(1+\frac{4}{v_0^2}\Big)\frac{M^2}{b^2}.
\end{eqnarray}

The weak-field Schwarzschild-de Sitter deflection angle of light, from Eq. \eqref{eqn103}, is 
\begin{eqnarray}\label{eqn105}
		2\varepsilon(1)|_{-\frac{1}{3}}&\approx&\frac{4M}{ b}+\frac{15\pi}{4}\frac{M^2}{b^2}-\frac{\Lambda b^3}{6M}+\frac{5\pi}{32}\Lambda b^2-\Big[\frac{101}{96}-\frac{225\pi^2}{1024}\Big]M\Lambda b\cr&&\cr&& +\Big[\frac{1725\pi}{512}-\frac{7875\pi^3}{4096}\Big]M^2\Lambda.
\end{eqnarray}

The velocity corrections due to the first and second order Schwarzschild contributions and $\Lambda$-induced contribution to the deflection angle given in Eq. \eqref{eqn103} are as follows

\begin{eqnarray}\label{eqn106}
	\Delta_M(v_0)=\Big(\frac{1}{v_0^2}-1\Big)\frac{2M}{\tilde{\beta} b},\qquad
	\Delta_{M^2}(v_0)=\Big(\frac{1}{v_0^2}-1\Big)\frac{3\pi M^2}{\tilde{\beta}^2 b^2},
\end{eqnarray}
\begin{eqnarray}\label{eqn107}
	\Delta_{\Lambda_1}(v_0)=\Big(\frac{1-v_0^2}{1+v_0^2}\Big)\frac{\Lambda b^3}{6M},\qquad
	\Delta_{\Lambda_2}(v_0)=-\frac{(5-6v_0^2+v_0^4)\pi}{32(1+v_0^2)^2\tilde{\beta}}\Lambda b^2,
\end{eqnarray}
\begin{eqnarray}\label{eqn108}
	\Delta_{\Lambda_3}(v_0)=\Big[\frac{9\pi^2}{8}\frac{v_0^2(4+v_0^2)^2}{(1+v_0^2)^3}-\frac{(7v_0^2+16)}{(1+v_0^2)}-\frac{225\pi}{32}+\frac{23}{2}\Big]\frac{M\Lambda b}{16x^2},
\end{eqnarray}
\begin{eqnarray}\label{eqn109}
	\Delta_{\Lambda_4}(v_0)=\Bigg[\frac{5(4+v_0^2)(7v_0^2+16)}{(1+v_0^2)^2}-\frac{21\pi^2v_0^2(4+v_0^2)^3}{2(1+v_0^2)^4}-\frac{575}{4}+\frac{2625\pi^2}{32}\Bigg]\frac{3\pi M^2\Lambda}{128x^3}.
\end{eqnarray}

And for $\omega_q=-1$, the solution of Eq. \eqref{eqn66} is given by

\begin{eqnarray}\label{eqn110}
	u|_{-1}&=&\frac{\sin\sqrt{x}\phi}{b}+\frac{M}{2x b^2}\Big(1+\frac{2}{v_0^2}+\cos2\sqrt{x}\phi\Big)+\Big(1-\frac{1}{v_0^2}\Big)\Big(\frac{\Lambda b}{6x}+\frac{\mathcal{N}b}{2x}\Big)\frac{\cos^2\sqrt{x}\phi}{\sin\sqrt{x}\phi}\cr&&+\frac{3M^2}{16x^2 b^3}\Big[2\Big(1+\frac{4}{v_0^2}\Big)(\pi-2\sqrt{x}\phi)\cos\sqrt{x}\phi-\sin3\sqrt{x}\phi\Big]\cr&&+\frac{M}{6x^2}\Big(1-\frac{1}{v_0^2}\Big)(\Lambda+3\mathcal{N})(3-\cos2\sqrt{x}\phi)-\frac{(v_0^2-1)(\Lambda+3\mathcal{N})M}{6x^2v_0^4 \sin^2\sqrt{x}\phi}\Big[3v_0^2\sin\sqrt{x}\phi\cr&&-4+3(1-v_0^2)\cos\sqrt{x}\phi \sin^2\sqrt{x}\phi \ln\Big|\cot\frac{\sqrt{x}\phi}{2}\Big|\Big],
\end{eqnarray}
where $x=1-\hat{\alpha}$.

The corresponding total deflection angle is obtained as

\begin{eqnarray}\label{eqn111}
	2\varepsilon(v_0)|_{-1}&\approx&2\Big(1+\frac{1}{v_0^2}\Big)\frac{M}{x b}+\frac{3\pi}{4}\Big(1+\frac{4}{v_0^2}\Big)\frac{M^2}{x^2b^2}-\frac{v_0^2\Lambda b^3}{3(1+v_0^2)M}+\frac{\pi}{8}\frac{v_0^2(4+v_0^2)}{(1+v_0^2)^2x}\Lambda b^2\cr&&\cr&&+\Big[\frac{27\pi^2}{64}\frac{v_0^2(4+v_0^2)^2}{(1+v_0^2)^3} -\frac{3(7v_0^2+16)}{16(1+v_0^2)}-\frac{1}{x}\Big]\frac{M \mathcal{N} b}{x^2}+\Bigg[\frac{9\pi^2}{128}\frac{v_0^2(4+v_0^2)^2}{(1+v_0^2)^3}-\frac{(7v_0^2+16)}{16(1+v_0^2)}-\frac{1}{3x}\Bigg]\frac{M\Lambda b}{x^2}\cr&&\cr&&+\Big[\frac{45\pi}{128}\frac{(4+v_0^2)(7v_0^2+16)}{(1+v_0^2)^2}-\frac{189\pi^3}{256}\frac{v_0^2(4+v_0^2)^3}{(1+v_0^2)^4}\Big]\frac{M^2\mathcal{N}b}{x^3}+\frac{\pi}{8}\frac{v_0^2(4+v_0^2)b^2\Lambda}{(1+v_0^2)^2x}\cr&&\cr&&-\frac{v_0^2\mathcal{N}b^3}{(1+v_0^2)M}+\Bigg[\frac{15\pi}{128}\frac{(4+v_0^2)(7v_0^2+16)}{(1+v_0^2)^2}-\frac{63\pi^3}{256}\frac{v_0^2(4+v_0^2)^3}{(1+v_0^2)^4}\Bigg]\frac{M^2\Lambda}{x^3}.
\end{eqnarray}

In the limiting case, i.e., $\hat{\alpha}=0$, $\mathcal{N}=0$, and $\Lambda=0$, the above Eq. \eqref{eqn111} reduces to the Schwarzschild deflection angle for massive particles up to second order as follows:
\begin{eqnarray}\label{eqn112}
	2\varepsilon(v_0)|_{Schw}=2\Big(1+\frac{1}{v_0^2}\Big)\frac{M}{b}+\frac{3\pi}{4}\Big(1+\frac{4}{v_0^2}\Big)\frac{M^2}{b^2}.
\end{eqnarray}

Also, we obtain the weak-field Schwarzschild-de Sitter deflection angle of light from Eq. \eqref{eqn111} by taking the limit $v_0\rightarrow1$, $\hat{\alpha}=0$, and $\mathcal{N}=0$:

\begin{eqnarray}\label{eqn113}
	2\varepsilon(1)|_{-1}&\approx&\frac{4M}{ b}+\frac{15\pi}{4}\frac{M^2}{b^2}-\frac{\Lambda b^3}{6M}+\frac{5\pi}{32}\Lambda b^2+\Bigg[\frac{225\pi^2}{1024}-\frac{101}{96}\Bigg]M\Lambda b\cr&&\cr&&+\Bigg[\frac{1725\pi}{512}-\frac{7875\pi^3}{4096}\Bigg]M^2\Lambda.
\end{eqnarray}

The velocity corrections due to the first and second order Schwarzschild contributions, $\Lambda$-induced contributions and $\mathcal{N}$-induced contributions to the deflection angle given in Eq. \eqref{eqn111} are as follows
\begin{eqnarray}\label{eqn114}
	\Delta_M(v_0)=\Big(\frac{1}{v_0^2}-1\Big)\frac{2M}{x b},\qquad
	\Delta_{M^2}(v_0)=\Big(\frac{1}{v_0^2}-1\Big)\frac{3\pi M^2}{x^2 b^2},
\end{eqnarray}
\begin{eqnarray}\label{eqn115}
	\Delta_{\Lambda_1}(v_0)=\Big(\frac{1-v_0^2}{1+v_0^2}\Big)\frac{\Lambda b^3}{6M},\qquad
	\Delta_{\Lambda_2}(v_0)=-\frac{(5-6v_0^2+v_0^4)\pi}{32(1+v_0^2)^2x}\Lambda b^2,
\end{eqnarray}
\begin{eqnarray}\label{eqn116}
	\Delta_{\Lambda_3}(v_0)=\Big[\frac{9\pi^2}{8}\frac{v_0^2(4+v_0^2)^2}{(1+v_0^2)^3}-\frac{(7v_0^2+16)}{(1+v_0^2)}-\frac{225\pi}{32}+\frac{23}{2}\Big]\frac{M\Lambda b}{16x^2},,
\end{eqnarray}
\begin{eqnarray}\label{eqn117}
	\Delta_{\Lambda_4}(v_0)=\Bigg[\frac{5(4+v_0^2)(7v_0^2+16)}{(1+v_0^2)^2}-\frac{21\pi^2v_0^2(4+v_0^2)^3}{2(1+v_0^2)^4}-\frac{575}{4}+\frac{2625\pi^2}{32}\Bigg]\frac{3\pi M^2\Lambda}{128x^3}.
\end{eqnarray}
\begin{eqnarray}\label{eqn118}
	\Delta_{\mathcal{N}_1}(v_0)=\Big(\frac{1-v_0^2}{1+v_0^2}\Big)\frac{\mathcal{N}b^3}{2M},\qquad\Delta_{\mathcal{N}_2}(v_0)=-\frac{(5-6v_0^2+v_0^4)3\pi}{32(1+v_0^2)^2x}\mathcal{N}b^2,
\end{eqnarray}
\begin{eqnarray}\label{eqn119}
	\Delta_{\mathcal{N}_3}(v_0)=\Bigg[\frac{9\pi^2}{4}\frac{v_0^2(4+v_0^2)^2}{(1+v_0^2)^3}-\frac{7v_0^2+16}{1+v_0^2}-\frac{225\pi^2}{32}-\frac{23}{2}\Bigg]\frac{3M\mathcal{N}b}{16x^2}.
\end{eqnarray}
\begin{eqnarray}\label{eqn120}
	\Delta_{\mathcal{N}_4}(v_0)=\Bigg[\frac{5(4+v_0^2)(7v_0^2+16)}{(1+v_0^2)^2}-\frac{21\pi^2}{2}\frac{v_0^2(4+v_0^2)^3}{(1+v_0^2)^4}-\frac{575}{4}+\frac{2625\pi^2}{32}\Bigg]\frac{9\pi M^2\mathcal{N}}{128x^3}.
\end{eqnarray}

\textbf{Acknowledgements}: The first author acknowledges the CSIR-UGC, New Delhi, India, vide letter No. 251610050813 for financial support.


\begin{thebibliography}{0}
\bibitem{ReggeWheeler1957} Regge, T., Wheeler, J.:  Phys. Rev. {\bf 108},
1063 (1957)
\bibitem{Zerilli1971}  Zerilli, F.: Phys. Rev. D {\bf 2},
2141 (1970)
\bibitem{Zerilli1974} Zerilli, F.: Phys. Rev. D {\bf 9},
860 (1974)
\bibitem{Moncrief19741975} Moncrief, V.: Phys. Rev. D {\bf 9},
2707 (1974); {\bf 10}, 1057 (1974); {\bf 12}, 1526 (1975)
\bibitem{Teukolsky1972} Teukolsky, S.: Phys. Rev. Lett. {\bf 29},
1114 (1972)
\bibitem{ChandrasekharDetweiler1975} Chandrasekhar,S., Detweiler, S.: Proc. R. Soc. London, Ser. A, {\bf 344},
441 (1975)
\bibitem{Vishveshwara1970} Vishveshwara, C.V.:  Nature, {\bf 227},
936 (1970)
\bibitem{Chandrasekhar1983} Chandrasekhar, S.: The Mathematical Theory of Black Holes. Oxford Univ. Press, Oxford
(1983)
\bibitem{CardosoLemos2001} Cardoso, V., Lemos, J.P.S.: Phys. Rev. D {\bf 64},  084017 (2001)
\bibitem{Cho2003} Cho,  H.T.: Phys. Rev. D {\bf 68}, 024003 (2003)
\bibitem{PriyobartaChoudhuryIbungochoubaGogoi2015} Priyobarta, Y.S., Choudhury, J., Ibungochouba,T.S., Gogoi, D.J.: Eur. Phys. J. Plus {\bf 140}, 1118 (2025)
\bibitem{ChoudhuryPriyobartaGogoiIbungochouba2026} Choudhury, J., Priyobarta, Y.S., Gogoi, D.J., Ibungochouba, T.S. arXiv:2607.20839v1 [gr-qc] 23 Jul 2026
\bibitem{ShuShen2005}Fu-Wen Shu, You-Gen Shen,: Physics Letters B {\bf 619}, 340-346 (2005)
\bibitem{PriyobartaIbungochouba2024} Priyobarta, Y.S., Ibungochouba, T.S.: Eur. Phys. J. C {\bf 84}, 1245 (2024)

\bibitem{MediaPriyobartaOnikaIbungochouba2025} Media, N., Priyobarta, Y.S.,  Onika, Y.L., Ibungochouba, T.S.: Gen. Relativ. Gravit. {\bf 57}, 80 (2025)
\bibitem{Echeverria1989} Echeverria, E.: Phys. Rev. D {\bf 40}, 3194 (1989)
\bibitem{ManfrediMureikaMoffat2018} Manfredi, L., Mureika, J.,  Moffat, J.: Phys. Lett. B {\bf 779}, 492–497 (2018)
\bibitem{PriyobartaRoshilaIbungochouba2025} Priyobarta, Y.S., Roshila, I.D., Ibungochouba, T.S.: Nucl. Phys. B {\bf 1018}, 117006 (2025)
\bibitem{RoshilaPriyobartaGogoiIbungochouba2026} Roshila, I.D., Priyobarta, Y.S., Gogoi, D.J., Ibungochouba, T.S.: arXiv:2608.09326v1 [gr-qc] (2026)

\bibitem{BlomeMashhood1984} Blome, H. J., Mashhoon, B.: Phys. Lett. A {\bf 100}, 231 (1984)

\bibitem{Leaver1985} Leaver, E.W.: Proc. R. Soc. Lond. A {\bf 402}, 285 (1985)

\bibitem{Iyer1987} Iyer, S.: Phys. Rev. D {\bf 35}, 3632 (1987)

\bibitem{FerrariMashhood2003} Ferrari,V., Mashhoon, B.: Phys. Rev. D {\bf 30}, 295 (1984)
\bibitem{KonoplyaZhidenko2011} Konoplya, R.A., Zhidenko, A.F.:  Rev. Mod. Phys. {\bf 83}, 793 (2011)
\bibitem{ChoCornell2009} Cho, H.T., Cornell, A.S., Doukas, J., Naylor, W.:  Phys. Rev. D {\bf 80}, 064022 (2009)
\bibitem{ChoCornell2010} Cho, H.T., Cornell, A.S., Doukas, J., and  Naylor, W.: Class. Quant. Grav. {\bf 27}, 155004 (2010)

\bibitem{Letelier1979} Letelier, P.S.: Phys. Rev. D {\bf 20}, 1294 (1979)
\bibitem{Letelier1981} Letelier, P.S.: Il Nuovo Cim. (1971–1996) {\bf 63}, 519 (1981)

\bibitem{NewmanJanis1965} Newman, E.T., Janis, A.I.: J. Math. Phys. {\bf 6}, 915 (1965)

\bibitem{BarbosaBezerra2016} Barbosa, D., Bezerra, V.: Gen. Relativ. Gravit. {\bf 48}, 149 (2016)

\bibitem{RiessKnop199820042003a} Riess, A.G., et al.: Astron. J. {\bf 116},
1009 (1998)
\bibitem{RiessKnop199820042003b}  Riess, A.G.: Astrophys. J. {\bf 607}, 665 (2004)
\bibitem{RiessKnop199820042003c} Knop, R. A., et al.:  Astrophys. J. {\bf 598}, 102 (2003)


\bibitem{BernardisMillerHalversonMasonSpergelPage200019992002200320032003a} de Bernardis, P., et al.: Nature {\bf 404}, 955 (2000)
\bibitem{BernardisMillerHalversonMasonSpergelPage200019992002200320032003b} Miller, A.D., et al.: Astrophys. J. Lett. {\bf 524}, L1 (1999)
\bibitem{BernardisMillerHalversonMasonSpergelPage200019992002200320032003c} Halverson, N.W., et al.: Astrophys. J. {\bf 568}, 38 (2002)
\bibitem{BernardisMillerHalversonMasonSpergelPage200019992002200320032003d} Mason, B.S., et al.: Astrophys. J. {\bf 591}, 540 (2003)
\bibitem{BernardisMillerHalversonMasonSpergelPage200019992002200320032003e} Spergel, D.N., et al.: Astrophys. J. Suppl. {\bf 148}, 175 (2003)
\bibitem{BernardisMillerHalversonMasonSpergelPage200019992002200320032003f} Page, L., et al.: Astrophys. J. Suppl. {\bf 148}, 233 (2003)

\bibitem{ScrantonTegmark20032004a} Scranton, R., et al.: Preprint astro-ph/0307335, (2003)
\bibitem{ScrantonTegmark20032004b} Tegmark, M., et al.: Phys. Rev. D {\bf 69}, 103501 (2004)

\bibitem{WeinbergOlivePospelovAlcaniz198920022004} Weinberg, S.: Rev. Mod. Phys. {\bf 61}, 1 (1989)
\bibitem{WetterichRatraCaldwellChiba1988198819982000} Wetterich, C.:  Nucl. Phys. B {\bf 302}, 668 (1988)

\bibitem{ChibaScherrer20002004} Chiba, T., Okabe, T., Yamaguchi, M.: Phys. Rev. D {\bf 62}, 023511 (2000)
\bibitem{MazumdarFairbairnFeinstein200120022002} Mazumdar, A., Panda, S.,  Perez-Lorenzana, A.: Nucl. Phys. B {\bf 614}, 101 (2001)

\bibitem{SchulzCaldwell20012002} Schulz, A.E., White, M.: Phys. Rev. D {\bf 64}, 043514 (2001)
\bibitem{Kiselev2003} Kiselev, V.V.: Class. Quantum Grav. {\bf 20}, 1187–98 (2003)

\bibitem{Turner1990} Turner, E.L.: Astrophys. J. Lett. {\bf 365}, L43 (1990)
\bibitem{BartelmannSchneider2001} Bartelmann, M., Schneider, P.: Phys. Rep. {\bf 340}, 291–472 (2001)
\bibitem{Sauer2010} Sauer, T.: Einstein Online Band {\bf 4}, 3–1005 (2010)

\bibitem{Will2018} Will, C.: Theory and Experiment in Gravitational Physics (Cambridge University Press, Cambridge), (2018)
\bibitem{PriyobartaMediaIbungochouba2025} Priyobarta, Y.S., Media, N., Ibungochouba, T.S.: Eur. Phys. J. C {\bf 85}, 1223 (2025)
\bibitem{RoshilaMediaPriyobartaIbungochouba2026} Roshila, I.D., Media, N., Priyobarta, Y.S., Ibungochouba, T.S.: arXiv:2604.05686v1 [gr-qc], (2026)
\bibitem{ScheinderEhlessPsaltis2018} Schneider, P., Ehlers, J., Psaltis, D.: Phys. Rev. D {\bf 97}, 084035 (2018)

\bibitem{GibbonsWerner2008} Gibbons, G.W., Werner, M.C.: Class. Quantum Grav. {\bf 25}, 235009 (2008)
\bibitem{Ishihara2016} Ishihara, A., Suzuki, Y., Ono, T., Kitamura, T., Asada, H.: Phys. Rev. D {\bf 94}, 084015 (2016)
\bibitem{RindlerIshak2007} Rindler, W., Ishak, M.: Phys. Rev. D {\bf 76}, 043006 (2007)
\bibitem{SultanaKazans2010} Sultana, J., Kazanas, D.: Phys. Rev. D {\bf 81}, 124037 (2010)
\bibitem{GurtugMangut2019} Gurtug, O., Mangut, M.: Phys. Rev. D {\bf 99}, 084003 (2019)

\bibitem{IshakRindler2008} Ishak, M., Rindler, W., Dossett, J., Moldenhauer, J., Allison, C.: Mon. Not. R. Astron. Soc. {\bf 388}, 1279-1283 (2008)
\bibitem{HeZhou202} He, G., Zhou, X., Feng, Z., Mu, X., Wang, H., Li, W., Pan, C., Lin, W.: Eur. Phys. Rev. J. C {\bf 80}, 835 (2020)

\bibitem{Sultana2013} Sultana, J.: Phys. Rev. D {\bf 88}, 042003 (2013)

\bibitem{Dias2019} Dias da Costa, M.M., Toledo, J.M., Bezerra, V.B.: Int. J. Mod. Phys. D {\bf 28}, 1950074 (2019)

\bibitem{TeukolskyPress19731974} Teukolsky, S.A.: Astrophys. J. {\bf 185}, 635 (1973)
\bibitem{Press1973} Press, W.H., Teukolsky, S.A.: Astrophys. J. {\bf 185}, 649 (1973)
\bibitem{NewmanGoldberg19661967} Newman, E.T., Penrose, R.: J. Math. Phys. {\bf 7}, 863 (1966)
\bibitem{AndersonPrice19881991} Anderson, A.: Phys. Rev. D {\bf 37}, 536 (1988)

\bibitem{SchutzWill1985} Schutz, B.F., Will, C.M.: Astrophys. J. Lett. {\bf 291}, L33 (1985)
\bibitem{IyerWill1987}  Iyer, S., Will, C.M.: Phys. Rev. D {\bf 35}, 3621 (1987)
\bibitem{Konoplya2019} Konoplya, R.A., Zhidenko, A., Zinhailo, A.F.: Class. Quant. Grav. {\bf 36}, 155002 (2019)
\bibitem{Ciftci2003} Ciftci, H., Hall, R.L., Saad, N.: J. Phys. A {\bf 36}, 11807–11816 (2003)
\bibitem{Ciftci2005} Ciftci, H., Hall, R.L., Saad, N.: Phys. Lett. A {\bf 340}, 388–396 (2005)
\bibitem{Bayrak2006} Bayrak, O., Boztosun, I.: J. Phys. A {\bf 39}, 6955 (2006)
\bibitem{BayrakKocak2006} Bayrak, O.,  Kocak, G., Boztosun, I.: J. Phys. A {\bf 39}, 11521 (2006)
\bibitem{Champion2008} Champion, B., Hall, R.L., Saad, N.: Int. J. Mod. Phys. A {\bf 23}, 1405 (2008)
\bibitem{Ponglertsakul2019} Ponglertsakul, S., Tangphati, T., Burikham, P.: Phys. Rev. D {\bf 99}, 084002 (2019)
\bibitem{Ponglertsakul2020} Ponglertsakul, S., Gwak, B.: Eur. Phys. J. C {\bf 80}, 1023 (2020)
\bibitem{Wuthicharn2022} Wuthicharn, T., Ponglertsakul, S., Burikham, P.: Int. J. Mod. Phys. D {\bf 31}, 2150127 (2022)
\bibitem{Liu2023} Liu, H.: Eur. Phys. J. C {\bf 83}, 935 (2023)

\bibitem{priyojhep}Priyobarta, Y.S.,  Ibungochouba, T.S.: JHEP {\bf 06}, 54 (2023)
\bibitem{ibungo2010b}Meitei, I.A., Singh, K.Y., Ibohal, N.: Astrophys. Space Sci. {\bf 327}, 67-69 (2010)

\bibitem{Barakat2005} Barakat, T., Abodayeh, K., Mukheimer, A.: J. Phys. A Math. Gen. {\bf 38}, 1299 (2005)

\bibitem{Peebles2003} Peebles, P.J.E., Ratra, B.: Rev. Mod. Phys. {\bf 75}, 559 (2003)
\bibitem{Komatsu2011} Komatsu, E., et al.: Astrophys. J. Suppl. {\bf 192}, 18 (2011)

\bibitem{Liu2016} Liu, X., Yang, N., Jia, J.: Class. Quant. Grav. {\bf 33}, 175014 (2016)
\bibitem{Accioly2002} Accioly, A., Ragusa, S.: Class. Quant. Gravit. {\bf 19}, 5429 (2002)
\bibitem{Accioly2003} Accioly, A., Ragusa, S.:  Class. Quant. Gravit. {\bf 20}, 4963 (2003)
\bibitem{Crisnejo2018} Crisnejo, G., Gallo, E.: Phys. Rev. D {\bf 97}, 124016 (2018)
\bibitem{Jusufi2018} Jusufi, K.: Phys. Rev. D {\bf 98}, 064017 (2018).
\bibitem{JusufiBanerjee2019} Jusufi, K., Banerjee, A., Gyulchev, G., Amir, M.: Eur. Phys. J. C  {\bf 79}, 28 (2019)
\bibitem{Jusufi2019} Jusufi, K.: arXiv:1906.12186 (2019)

\bibitem{Arakida2012} Arakida, H., Kasai, M.: Phys. Rev. D {\bf 85}, 023006 (2012)

\bibitem{IshakRindler2010} Ishak, M., Rindler, W.: Gen. Relat. Gravit. {\bf 42}, 2247 (2010)

\bibitem{Crisnejo2019} Crisnejo, G., Gallo, E., Jusufi, K.: Phys. Rev. D {\bf 100}, 104045 (2019)
\bibitem{Pang2019} Pang, X., Jia, J.: Class. Quant. Gravit. {\bf 36}, 065012 (2019)
\bibitem{CrisnejoGalloVillanueva2019}  Crisnejo, G., Gallo, E., Villanueva, J.R.: Phys. Rev. D {\bf 100}, 044006 (2019)
\bibitem{Li2020} Li, Z., He, G., Zhou, T.: Phys. Rev. D {\bf 101}, 044001 (2020)
\bibitem{LiJia2020} Li, Z., Jia, J.: Eur. Phys. J. C {\bf 80}, 157 (2020)
\bibitem{Jia2020} Jia, J.: Eur. Phys. J. C {\bf 80}, 242 (2020)
\bibitem{HeLin2016}  He, G., Lin, W. Class. Quant. Gravit. {\bf 33}, 095007 (2016)
\bibitem{HeLin2017}  He, G., Lin, W.: Class. Quant. Gravit. {\bf 34}, 105006 (2017)

\bibitem{Chatzopoulos2015} Chatzopoulos, S., et al.:  Mon. Not. R. Astron. Soc. {\bf 447}, 948 (2015)
\bibitem{Bland-Hawthorn2016} Bland-Hawthorn, J.,  Gerhard, O.: Annu. Rev. Astron. Astrophys. {\bf 54}, 529 (2016)
\bibitem{Parsa2017} Parsa, M., et al.: Astrophys. J. {\bf 845}, 22 (2017)
\bibitem{McMillan2017} McMillan, P.J.: Mon. Not. R. Astron. Soc. {\bf 465}, 76 (2017)
\bibitem{Chen2014} Chen, D.:  J. Instrum. {\bf 9}, C04040 (2014)
\bibitem{Li2015} Li, H., Li, B., Cao, Y., Chen, D., Li, L.: Proc. SPIE {\bf 9622}, 96221A (2015)
\bibitem{Laskin2006} Laskin, R.A.: Proc. SPIE Int. Soc. Opt. Eng. {\bf 6268}, 626823 (2006)
\bibitem{Shao2009} Shao, M., Nemati, B.: Publ. Astron. Soc. Pac. {\bf 121}, 41 (2009)

\bibitem{Perryman2001} Perryman, M.A.C., et al.: Astron. Astrophys. {\bf 369}, 339 (2001)
\bibitem{Mignard2007} Mignard, F., et al.: Earth Moon Planets {\bf 101}, 97 (2007)
\bibitem{Prusti2016} Prusti, T., et al.: Gaia Collaboration, Astron. Astrophys. {\bf 595}, A1 (2016)
\bibitem{Malbet2012} Malbet, F., et al.: Exp. Astron. {\bf 34}, 385 (2012)
\bibitem{F.Malbet2014} Malbet, F., et al.: Int. J. Space Sci. Eng. {\bf 2}, 3 (2014)
\bibitem{Malbet2014} Malbet, F., et al.: Proc. SPIE {\bf 9143}, 91432L (2014)
\bibitem{Allen1998} Allen, S.W.: Mon. Not. R. Astron. Soc. {\bf 296}, 392 (1998)

\bibitem{Kalbeisch1979} Kalbfleisch, G.R.,  Baggett, N., Fowler, E.C., Alspector, J.: Phys. Rev. Lett. {\bf 43}, 1361 (1979)
\bibitem{Alvarez2012} Alvarez, P.S., et al.: Phys. Lett. B {\bf 716}, 401 (2012)
\bibitem{Adam2012} Adam, T., et al.: J. High Energy Phys. {\bf 10}, 093 (2012)
\bibitem{Adamson2015} Adamson, P., et al.: Phys. Rev. D {\bf 92}, 052005 (2015)

\bibitem{Zheng2014} Zheng, Z., et al.: Astrophys. J. {\bf 785}, L23 (2014)
\bibitem{Boubert2020} Boubert, D., Erkal, D., Gualandris, A.: Mon. Not. R. Astron. Soc. {\bf 497}, 2930 (2020)



\end{thebibliography}
\end{document}